\documentclass{lmcs} 

\usepackage{hyperref}
\usepackage{cleveref}
\usepackage{thm-restate}
\usepackage{stmaryrd}

\usepackage{tikz}
\usepackage{tikz-cd}

\usetikzlibrary{calc, arrows.meta, hobby, decorations.markings, patterns, positioning}

\usepackage{xcolor}

\definecolor{Desire}{HTML}{eb3b5a} 
\definecolor{Boyzone}{HTML}{2d98da} 
\definecolor{NYC Taxi}{HTML}{f7b731} 
\definecolor{Algal Fuel}{HTML}{20bf6b} 
\definecolor{Innuendo}{HTML}{a5b1c2} 

\colorlet{cBlue}{Boyzone}
\colorlet{cYellow}{NYC Taxi}
\colorlet{cGreen}{Algal Fuel}
\colorlet{cRed}{Desire}
\colorlet{cGrey}{Innuendo}
\usepackage[xcolor, cleveref, notion, quotation, electronic]{knowledge}
\usepackage{mathcommand}
\knowledgeconfigure{protect quotation={tikzcd}}
\knowledgeconfigure{diagnose line=true, diagnose bar=true}

\definecolor{Dark Ruby Red}{HTML}{580507}
\definecolor{Dark Blue Sapphire}{HTML}{053641}
\definecolor{Dark Gamboge}{HTML}{be7c00}

\IfKnowledgePaperModeTF{
}{
    \knowledgestyle{intro notion}{color={Dark Ruby Red}, emphasize}
    \knowledgestyle{notion}{color={Dark Blue Sapphire}}
    \hypersetup{
        colorlinks=true,
        breaklinks=true,
        linkcolor={cGreen}, 
        citecolor={cGreen}, 
        filecolor={cGreen}, 
        urlcolor={cGreen},
    }
    \IfKnowledgeElectronicModeTF{
    }{
        \knowledgeconfigure{anchor point color={Dark Ruby Red}, anchor point shape=corner}
        \knowledgestyle{intro unknown}{color={Dark Gamboge}, emphasize}
        \knowledgestyle{intro unknown cont}{color={Dark Gamboge}, emphasize}
        \knowledgestyle{kl unknown}{color={Dark Gamboge}}
        \knowledgestyle{kl unknown cont}{color={Dark Gamboge}}
    }
}
\input{kl/abbreviations.kl}
\input{kl/complexity.kl}
\input{kl/notions.kl}

\usepackage{amssymb} 
\usepackage{dutchcal} 
\usepackage{xspace} 
\usepackage{booktabs} 
\usepackage{bbding} 

\usepackage{caption}
\usepackage{subcaption}
\usepackage{adforn}

\definecolor{Desire}{HTML}{eb3b5a} 
\definecolor{Boyzone}{HTML}{2d98da} 
\definecolor{Royal Blue}{HTML}{3867d6} 
\definecolor{NYC Taxi}{HTML}{f7b731} 
\definecolor{Beniukon Orange}{HTML}{fa8231}
\definecolor{Algal Fuel}{HTML}{20bf6b} 
\definecolor{Innuendo}{HTML}{a5b1c2} 
\definecolor{Twinkle Blue}{HTML}{d1d8e0} 
\definecolor{Blue Horizon}{HTML}{4b6584} 
\definecolor{Gloomy Purple}{HTML}{8854d0} 

\colorlet{cBlue}{Royal Blue}
\colorlet{cYellow}{NYC Taxi}
\colorlet{cOrange}{Beniukon Orange}
\colorlet{cGreen}{Algal Fuel}
\colorlet{cRed}{Desire}
\colorlet{cGrey}{Innuendo}
\colorlet{cDarkGrey}{Blue Horizon}
\colorlet{cLightGrey}{Twinkle Blue}
\colorlet{cPurple}{Gloomy Purple}

\renewcommand{\epsilon}{\varepsilon}

\newif\ifproofappendix

\newrobustcmd\introinrestatable[1]{%
\ifproofappendix%
\kl{#1}%
\else%
\intro{#1}%
\fi%
}

\newrobustcmd\introstarinrestatable[1]{%
\ifproofappendix%
\kl{#1}%
\else%
\intro*#1%
\fi%
}

\newrobustcmd\introinrestatableopt[1]{%
\ifproofappendix%
\kl[#1]{#1}%
\else%
\intro[#1]{#1}%
\fi%
}

\usepackage{xpatch}
\usepackage{apptools}
\makeatletter
\xpatchcmd{\thmt@restatable}
{\csname #2\@xa\endcsname\ifx\@nx#1\@nx\else[{#1}]\fi}
{\IfAppendix{\csname #2\@xa\endcsname}{\csname #2\@xa\endcsname\ifx\@nx#1\@nx\else[{#1}]\fi}}
{}{} 
\makeatother

\newrobustcmd\recall[1]{
  \proofappendixtrue%
    #1*
  \proofappendixfalse%
}

\usepackage[backgroundcolor=orange!20, textcolor={Dark Ruby Red}, textsize=tiny]{todonotes}
\definecolor{green}{RGB}{0,120,0}
\definecolor{hlyellow}{RGB}{250, 250, 190}
\definecolor{diegoeditcolor}{RGB}{210,210,255}
\definecolor{remieditcolor}{RGB}{210,255,210}

\definecolor{light-gray}{gray}{0.9}

\newcommand{\proofcase}[1]{\textbf{#1}~}

\colorlet{wrote}{cRed}
\colorlet{advised}{cBlue}
\newrobustcmd{\wrote}{\color{wrote}\scriptsize\text{wrote}}
\newrobustcmd{\advised}{\color{advised}\scriptsize\text{advised}}

\renewcommand{\phi}{\varphi}
\renewcommand{\leq}{\leqslant}
\renewcommand{\geq}{\geqslant}
\renewcommand{\emptyset}{\varnothing}
\knowledgenewrobustcmd{\lBrack}{\cmdkl{\llbracket}}
\knowledgenewrobustcmd{\rBrack}{\cmdkl{\rrbracket}}

\newcommand{\set}[1]{\{#1\}}
\newrobustcmd{\defeq}{\mathrel{\hat{=}}}
\newrobustcmd{\id}{\mathrm{id}}
\newcommand{\+}[1]{\mathcal{#1}}
\newrobustcmd{\Nat}{\mathbb{N}}
\newcommand{\dcup}{\mathop{\dot\cup}} 
\newrobustcmd\pset[1]{\+P(#1)} 
\newrobustcmd{\pto}{\rightharpoonup} 
\newrobustcmd{\dom}{\mathop{\textrm{dom}}} 
\newrobustcmd{\poly}{\mathop{\textrm{poly}}} 

\knowledgenewrobustcmd{\A}{\mathbb{A}} 
\knowledgenewrobustcmd{\Aext}{\cmdkl{\mathbb{A}^\pm}} 
\knowledgenewrobustcmd\vertex[1]{\cmdkl{V}(#1)}
\knowledgenewrobustcmd\edges[1]{\cmdkl{E}(#1)}

\knowledgenewrobustcmd\qvar{\footnotesize\bullet} 

\knowledgenewrobustcmd{\pathl}{\cmdkl{\mathbf{P}_{\!l}}} 

\knowledgenewrobustcmd\subaut[3]{#1\cmdkl{[#2,#3]}}

\knowledgenewrobustcmd\bagmap{\cmdkl{\mathbf{v}}}
\knowledgenewrobustcmd\tagmap{\cmdkl{\mathbf{t}}}
\knowledgenewrobustcmd\tagmappath[1]{\cmdkl{\mathbf{t}[#1]}}
\newrobustcmd\tagmappathprime[1]{%
  \withkl{\kl[\tagmappath]}{%
    \cmdkl{\mathbf{t}'[#1]}%
  }%
}

\knowledgenewrobustcmd{\atom}[1]{\,\raisebox{-.09em}{$\xrightarrow{\smash{#1}}$}\,}
\knowledgenewrobustcmd{\coatom}[1]{\,\raisebox{-.09em}{$\xleftarrow{\smash{#1}}$}\,}
\knowledgenewrobustcmd{\symatom}[1]{\,\raisebox{-.09em}{$\xrightleftharpoons{\smash{#1}}$}\,}
\knowledgenewrobustcmd{\atoms}[1]{\cmdkl{\textnormal{Atoms}}(#1)}
\knowledgenewrobustcmd{\contained}{\mathrel{\cmdkl{\subseteqq}}}
\newrobustcmd{\strcontained}{
  \mathrel{\withkl{\kl[\contained]}{\cmdkl{%
    \subsetneqq
  }}}
}
\disablecommand\equiv
\suggestcommand\equiv{Use instead \semequiv for semantical equivalence.}
\knowledgenewrobustcmd{\semequiv}{\mathrel{\cmdkl{\LaTeXequiv}}}
\knowledgenewrobustcmd{\nbatoms}[2][]{\cmdkl{\|}#2\cmdkl{\|^{#1}_{\textrm{at}}}}
\knowledgenewrobustcmd{\size}[1]{\cmdkl{\|}#1\cmdkl{\|}}
\knowledgenewrobustcmd{\vars}{\cmdkl{\textit{vars}}} 
\newrobustcmd{\collapse}{\approx}
\knowledgenewrobustcmd{\Exp}{\cmdkl{\textnormal{Exp}}} 

\knowledgenewrobustcmd{\UCtwoRPQ}{\cmdkl{\textnormal{UC2RPQ}}}
\newrobustcmd{\UCRPQ}{\kl[\UCtwoRPQ]{\textnormal{UCRPQ}}}
\newrobustcmd{\CtwoRPQ}{%
  \withkl{\kl[\UCtwoRPQ]}{\cmdkl{%
    \textnormal{C2RPQ}
  }}
}

\knowledgenewrobustcmd{\UCRPQSRE}{\ensuremath{\cmdkl{\textup{UCRPQ}(\textup{SRE})}}}
\newrobustcmd{\CRPQSRE}{%
  \withkl{\kl[\UCRPQSRE]}{\cmdkl{%
    \textup{CRPQ}(\textup{SRE})%
  }}%
}%

\knowledgenewrobustcmd{\homto}{\mathrel{\cmdkl{\raisebox{-.09em}{$\xrightarrow{\smash{\textit{\tiny hom}}}$}}}}
\newrobustcmd{\nothomto}{\mathrel{\withkl{\kl[\homto]}{\cmdkl{\raisebox{-.09em}{$\not\xrightarrow{\smash{\textit{\tiny hom}}}$}}}}}
\newcommand{\xrightarrowdbl}[2][]{%
  \xrightarrow[#1]{#2}\hspace{-.8em}\xrightarrow{}
}
\knowledgenewrobustcmd\surj{\mathrel{\cmdkl{\raisebox{-.09em}{$\xrightarrowdbl{\smash{\textit{\tiny hom}}}$}}}}
\knowledgenewrobustcmd{\fun}{f}

\knowledgenewrobustcmd{\class}{\mathcal{C}}
\knowledgenewrobustcmd{\Tw}[1][k]{\cmdkl{\mathcal{T\hspace{-.15em}w}_{#1\!}}}
\knowledgenewrobustcmd{\Pw}[1][k]{\cmdkl{\mathcal{P\hspace{-.05em}w}_{#1\!}}}
\knowledgenewrobustcmd{\ContrPw}[1][k]{\cmdkl{\mathcal{C\hspace{-.05em}p\hspace{-.05em}w}_{#1\!}}}
\knowledgenewrobustcmd{\PwOneWay}[1][k]{\cmdkl{\mathcal{1P\hspace{-.05em}w}_{#1\!}}}
\knowledgenewrobustcmd{\ContrPwOneWay}[1][k]{\cmdkl{\mathcal{1\hspace{-.08em}C\hspace{-.05em}p\hspace{-.05em}w}_{#1\!}}}
\knowledgenewrobustcmd{\ContrTw}[1][k]{\cmdkl{\mathcal{C\hspace{-.05em}t\hspace{-.05em}w}_{#1\!}}}
\knowledgenewrobustcmd{\TwOneWay}[1][k]{\cmdkl{\mathcal{1T\hspace{-.15em}w}_{#1\!}}}
\knowledgenewrobustcmd{\ContrTwOneWay}[1][k]{\cmdkl{\mathcal{1\hspace{-.08em}C\hspace{-.05em}t\hspace{-.05em}w}_{#1\!}}}
\newrobustcmd\bw{\textrm{bw}}

\newrobustcmd{\core}{\mathop{\textrm{core}}}

\knowledgenewrobustcmd{\Refin}[1][]{\cmdkl{\textnormal{Ref}^{\smash{#1}}}}
\knowledgenewrobustcmd{\MUA}[2]{\cmdkl{\ensuremath{\textnormal{App}_{#2}(#1)}}}
\knowledgenewrobustcmd{\MUAHom}[2]{\cmdkl{\ensuremath{\textnormal{App}_{#2}^{\smash{\star}}(#1)}}}
\knowledgenewrobustcmd{\MUAHomBounded}[3]{\cmdkl{\ensuremath{\textnormal{App}_{#2}^{\smash{\star,#3}}(#1)}}}
\knowledgenewrobustcmd{\type}{\cmdkl{\textnormal{type}}}
\knowledgenewrobustcmd{\Qapp}[1][k]{\cmdkl{\ensuremath{\textnormal{App}_{\Tw[#1]}^{\smash{\textup{zip}}}(\gamma)}}}
\knowledgenewrobustcmd{\contract}[1]{\cmdkl{[}#1\cmdkl{]}}

\knowledgenewrobustcmd\upquery[1]{#1^{\cmdkl{\uparrow}}}

\newrobustcmd\pitwo{\ensuremath{\Pi^p_2}}

\newrobustcmd\sigmatwo{\ensuremath{\Sigma^p_2}}

\knowledgenewrobustcmd\itemClosureInfCQ{\cmdkl{\textup{\textrm{(1)}}}}
\knowledgenewrobustcmd\itemClosureUCRPQ{\cmdkl{\textup{\textrm{(2)}}}}
\knowledgenewrobustcmd\itemClosureUCRPQSimple{\cmdkl{\textup{\textrm{(3)}}}}

\knowledgenewrobustcmd{\disjointUnion}{\mathrel{\cmdkl{+}}}
\knowledgenewrobustcmd{\1}[1]{\cmdkl{[}#1\cmdkl{]}}

\knowledgenewrobustcmd{\incompGraph}[2]{\cmdkl{\+{Inc}_{#1,#2}}}
\knowledgenewrobustcmd{\compL}{\cmdkl{\textnormal{\small(\textsc{comp}${}_\ell$)}}}
\knowledgenewrobustcmd{\compR}{\cmdkl{\textnormal{\small(\textsc{comp}${}_\textit{r}$)}}}
\knowledgenewrobustcmd{\compLpr}{\cmdkl{\textnormal{\small(\textsc{comp}${}'_\ell$)}}}
\knowledgenewrobustcmd{\compRpr}{\cmdkl{\textnormal{\small(\textsc{comp}${}'_\textit{r}$)}}}

\newcommand{\langClass}[1]{\mathsf{#1}}
\knowledgenewrobustcmd{\REG}{\cmdkl{\langClass{REG}}}
\knowledgenewrobustcmd{\RAT}{\cmdkl{\langClass{RAT}}}
\knowledgenewrobustcmd{\AUT}{\cmdkl{\langClass{AUT}}}
\knowledgenewrobustcmd{\REC}{\cmdkl{\langClass{REC}}}
\knowledgenewrobustcmd{\VPA}{\cmdkl{\langClass{VPA}}}

\knowledgenewrobustcmd\kREC[1][k]{\cmdkl{#1\textsc{-Rec}}}
\knowledgenewrobustcmd\kPROD[1][k]{\cmdkl{#1\textsc{-Prod}}}
\knowledgenewrobustcmd{\AutGraph}[2]{\cmdkl{\langle#1,#2\rangle}}\newcommand{\GT}{G_T}
\newcommand{\psymb}{\Box}
\newrobustcmd{\tb}{\mathord{\mathpalette\tbaux\relax}}
\newcommand{\tbaux}[2]{%
  \sbox0{$#1\sqcup$}%
  \hbox{%
    \kern.1\wd0%
    \vrule width .06\wd0 height .45\ht0 depth 0pt%
    \vrule width .68\wd0 height .06\wd0 depth 0pt%
    \vrule width .06\wd0 height .45\ht0 depth 0pt%
    \kern.1\wd0%
  }%
}
\knowledgenewrobustcmd{\Apush}[1][]{\cmdkl{\A^{\textit{push}}_{#1}}}
\knowledgenewrobustcmd{\Apop}[1][]{\cmdkl{\A^{\textit{pop}}_{#1}}} 
\knowledgenewrobustcmd{\Atrans}[1][]{\cmdkl{\A^{\textit{trans}}_{#1}}} 
\newcommand{\Aut}{\+A}
\newcommand{\lang}[1]{\+L(#1)}

\graphicspath{{./fig/}}

\NewCommandCopy{\proofqedsymbol}{\qedsymbol}
\newcommand{\exampleqedsymbol}{{$\triangle$}}
\AtBeginEnvironment{proof}{\renewcommand{\qedsymbol}{\proofqedsymbol}}
\AtBeginEnvironment{example}{%
  \pushQED{\qed}\renewcommand{\qedsymbol}{\exampleqedsymbol}%
}
\AtEndEnvironment{example}{\popQED\endexample}
\AtBeginEnvironment{exa}{%
  \pushQED{\qed}\renewcommand{\qedsymbol}{\exampleqedsymbol}%
}
\AtEndEnvironment{exa}{\popQED\endexample}

\crefname{thm}{Theorem}{Theorems}

\crefname{defi}{Definition}{Definitions}

\let\endexample\endexa
\crefname{exa}{Example}{Examples}

\crefname{rem}{Remark}{Remarks}

\crefname{obs}{Observation}{Observations}

\crefname{cor}{Corollary}{Corollaries}

\crefname{lem}{Lemma}{Lemmata}

\crefname{prop}{Proposition}{Propositions}

\crefname{clm}{Claim}{Claims}
\crefname{fact}{Fact}{Facts}
\crefname{nota}{Notation}{Notations}
\crefname{qu}{Question}{Questions}

\begin{document}

\title[Undecidability of Colorability for Automatic Graphs and Its Consequences]{Undecidability of Colorability for Automatic Graphs and Its Consequences for Separability Problems}

 \author[P.~Barceló]{Pablo Barceló\lmcsorcid{0000-0003-2293-2653}}[a]
 \author[D.~Figueira]{Diego Figueira\lmcsorcid{0000-0003-0114-2257}}[b]
 \author[R.~Morvan]{Rémi Morvan\lmcsorcid{0000-0002-1418-3405}}[c]

 \address{Institute for Mathematical and Computational Engineering, Pontifical Catholic University of Chile \& CENIA, Vicu\~na Mackenna 4860, Macul, Santiago, Chile}
 \address{Univ. Bordeaux, CNRS, Bordeaux INP, LaBRI, UMR5800, F-33400 Talence, France}
\address{Univ. Lille, CNRS, Centrale Lille, UMR 9189 CRIStAL, F-59000 Lille, France}

\begin{abstract}
We study the problem of deciding whether an automatic graph---a (possibly infinite) graph whose vertices are finite words, whose set of vertices is a regular language, and whose edge relation is recognized by a synchronous finite automaton---can be properly colored with finitely many colors, as well as the variant in which every color is required to be a regular language.
We show that both problems are undecidable.
In fact, the automatic graphs that have a regular coloring with two colors cannot be recursively separated from the automatic graphs of infinite chromatic number.
Since regular colorings of automatic graphs correspond to recognizable separators of automatic relations, it follows that it is undecidable whether two automatic relations can be separated by a recognizable relation, that is, by a finite union of products of regular languages; this confirms a conjecture recently made in the literature.
As a further consequence, the regular separability problem for visibly pushdown languages, which is known to be undecidable, remains undecidable for automata restricted to runs consisting of a single push phase followed by a single pop phase.
\end{abstract}

\maketitle

\section{Introduction}
\label{sec:intro}
\providecommand{\authorcheck}[1]{{\small\sffamily\textcolor{red}{[\textbf{CHECK:} #1]}}}

An "automatic graph"~\cite{BlumensathGradel00,IshiharaKR02,KuskeLohrey08,KuskeLohrey10} is a possibly infinite "graph" whose vertices are finite words, whose set of vertices is a "regular language", and whose set of edges is an "automatic relation", that is, a binary relation recognized by a finite automaton that reads its two input words synchronously, letter by letter.
"Automatic graphs@automatic graphs"---and, more generally, automatic structures~\cite{KhoussainovNerode95,BlumensathGradel00}---are among the best-behaved finitely presented infinite structures: they are effectively closed under first-order interpretations, and their first-order theory is decidable.
For properties that are not first-order definable the picture is far less favorable, and the algorithmic status of natural graph-theoretic problems on "automatic graphs" has to be investigated problem by problem, and most of them are undecidable~\cite{KuskeLohrey08,KuskeLohrey10}.

\paragraph*{Coloring automatic graphs.}
In this paper we study proper "colorings" of "automatic graphs" with finitely many colors.
There are two natural variants of this question: one may ask for an arbitrary "finite coloring", or for a \emph{regular} one, in which every color class is a "regular language"---so that the "coloring" is itself finitely presented by automata.
When the number $k \geq 2$ of colors is fixed, both variants are known to be undecidable: this was shown by K\"ocher~\cite{Kocher} for "$k$-colorings@$k$-coloring", and in~\cite{BarceloFM23} for "regular $k$-colorings@regular $k$-coloring", a notion that was introduced in the same paper.
The two problems nevertheless sit on opposite sides of the arithmetical hierarchy: the existence of a "$k$-coloring" is a co-recursively enumerable property, while the existence of a "regular $k$-coloring" is a recursively enumerable one.
The proof of~\cite{BarceloFM23} builds "automatic@automatic graph" trees, whose unique "$2$-coloring@$k$-coloring" may or may not be "regular@regular $k$-coloring"; it gives no information on "colorings" with more colors---and, indeed, an "automatic@automatic graph" tree without a "regular $2$-coloring" may well have a "regular $3$-coloring@regular $k$-coloring"~\cite[Example~4.5]{BarceloFM23}.
Whether it is decidable if a given "automatic graph" has a regular "coloring" with an arbitrary finite number of colors---the "regular colorability problem"---was left open in~\cite{BarceloFM23}, where it was conjectured to be undecidable~\cite[Conjecture~7.1]{BarceloFM23}; see also~\cite[Chapter~VIII]{MorvanThesis}.

Our main result settles this question in a strong form: one cannot even distinguish, algorithmically, the "automatic graphs" that have a "regular $2$-coloring" from those that have no "finite coloring" whatsoever.

\begin{theorem}\label{thm:intro-main}
    The class of "automatic graphs" having a "regular $2$-coloring" and the class of "automatic graphs" having infinite "chromatic number" are not "recursively separable".
\end{theorem}

In other words, there is no algorithm that answers `yes' on every "automatic graph" having a "regular $2$-coloring" and `no' on every "automatic graph" of infinite "chromatic number", whatever its behavior on the remaining inputs.
As a consequence, every coloring problem that is sandwiched between these two extreme cases is undecidable.
This is the case for the "regular colorability problem", but also for the problem of whether a graph admits a "finite coloring" and for the bounded variants mentioned above, for which we thus obtain a new, uniform proof.

The proof of \Cref{thm:intro-main} is a reduction from "reversible Turing machines@reversible TMs".
Given such a machine $T$, we build an "automatic graph" $G_T$ whose vertices are finite sequences of "configurations" of $T$, written on a common tape and separated by arbitrarily long blocks of a padding symbol.
There is an edge from a vertex $x$ to a vertex $y$ if $y$ is obtained from $x$ by letting every "configuration" perform one step of computation in place, by inserting an "initial configuration" at the front, and by erasing the last "configuration", which is required to be an "accepting@accepting configuration" one.
If $T$ "accepts", then the vertices that spell out the accepting run of $T$, laid out on the tape in all possible ways, induce in $G_T$ arbitrarily large "shift graphs@shift graph", whose "chromatic number" is unbounded by a classical result of Erd\H{o}s and Hajnal~\cite{ErdosHajnal1966}.
If $T$ "rejects", then the parity of the number of "reachable configurations" occurring in a vertex is a "regular $2$-coloring" of $G_T$: the reversibility of $T$ ensures that this number increases by exactly one along every edge, and the fact that $T$ halts ensures that its set of "reachable configurations" is a "regular language".
The theorem then follows from the fact that accepting and rejecting machines are not "recursively separable".

\paragraph*{Separating automatic relations.}
Our original motivation comes from the theory of relations over words~\cite{EM,Nivat,Berstel,FS93,Choffrut-survey}.
Classes of such relations are also used in databases and verification to build expressive languages: for instance, to query strings in relational databases~\cite{BLSS03}, to compare paths in graph databases~\cite{BarceloLLW12}, or to define string constraints for model checking~\cite{LB16}.
"Recognizable relations@recognizable relations"---finite unions of products of "regular languages"---are the simplest relations definable by automata, and form a strict subclass of the "automatic relations".
Deciding whether a given "automatic relation" is "recognizable@recognizable relation" is by now a well-understood problem~\cite{CCG06,DBLP:journals/dmtcs/LodingS19,BarceloICALP19,BGLZ22}.
The corresponding "separability problem" asks, given two "automatic relations" $R$ and $R'$, whether there is a "recognizable relation" that contains $R$ and is disjoint from $R'$.
In~\cite{BarceloFM23} we showed that this problem is equivalent to the "regular colorability problem" for "automatic graphs", and that it is undecidable when the shape of the separating relation is bounded.
\Cref{thm:intro-main} implies that the problem is undecidable in general, which was conjectured in~\cite{BarceloFM23}.

\paragraph*{Separating visibly pushdown languages.}
Another example of this phenomenon was found by Kopczy\'nski~\cite{Kopczynski16}, who showed that it is undecidable whether the languages of two "visibly pushdown automata" can be "separated@separates" by a "regular language".
The two problems are closely related: if one encodes a pair of words $(u,v)$ as a single word in which one of the two words is followed by the mirror image of the other, then a "length-preserving" "automatic relation" becomes the language of a "visibly pushdown automaton@visibly pushdown automata" of a very restricted form, whose runs consist of only two "phases"---a first one in which the automaton only pushes, and a second one in which it only pops---while "recognizable relations" become "regular languages".
Our result thus shows that regular separability of visibly pushdown languages is undecidable already for these two-"phase" automata, whereas the reduction of~\cite{Kopczynski16} produces automata with an unbounded number of "phases".

\medskip

Summing up, the main consequences of \Cref{thm:intro-main} are the following.
\begin{theorem}\label{thm:intro-summary}\hfill
    \begin{itemize}
        \item The problem of testing if an "automatic graph" has a finite coloring ("resp" a finite coloring whose colors are "regular languages") is undecidable (\Cref{cor:reg-col-pb-undec}).
        \item The problem of separating "automatic relations" by "recognizable relations" is undecidable (\Cref{cor:autrec-undec}), and so is its bounded version (\Cref{prop:undecidability-bounded-separability}).
        \item The problem of separating "visibly pushdown automata" over a common "pushdown alphabet" by "regular languages" is undecidable even for automata with only two "phases" (\Cref{cor:vpa-reg-sep-undec}).
    \end{itemize}
\end{theorem}

\paragraph*{Conference paper.}
Some of the results presented in this article were published in the conference paper~\cite{BarceloFM23}.
More precisely, the conference paper established the equivalence between the $\AUT/\REC$ "separability problem" and the "regular colorability problem" (\Cref{thm:reg-colorability-equiv-separability});
it proved the undecidability of the "regular $k$-colorability problem", and of the "separability problem" for "automatic relations" by "recognizable relations" of bounded size, for every fixed bound $k \geq 2$;
and it showed that the corresponding definability problems are decidable.
The unrestricted problems were left open, and conjectured to be undecidable.
The present article proves this conjecture.
\Cref{thm:2rc-infchrom-nonrecsep} and its proof are new, and so are all its consequences that do not involve a bound on the number of colors or on the size of the separator; in particular, the results on visibly pushdown languages are new.
The undecidability results of the conference paper are now obtained as corollaries of \Cref{thm:2rc-infchrom-nonrecsep}; this replaces the original proofs, which were based on a reduction from the regularity of the set of "reachable configurations" of a "reversible Turing machine@reversible TM".

\subsection*{AI Use Statement}
The proof of the main result of this article, \Cref{thm:2rc-infchrom-nonrecsep}, was obtained with the help of a generative AI system (Claude Fable 5.2, developed by Anthropic).
The authors submitted to the system the conference version of this work~\cite{BarceloFM23} together with the question it left open~\cite[Conjecture~7.1]{BarceloFM23}, and interacted with it at length.
After several unsuccessful attempts---including attempts, made at the authors' request, at proving that the problem is decidable---the system proposed the construction which the authors later simplified and streamlined to obtain the graph $\GT$ of \Cref{sec:autgraphs}, as well as the two arguments showing that $\GT$ has infinite "chromatic number" when $T$ "accepts", and a "regular $2$-coloring" when $T$ "rejects".
This construction builds on the authors' earlier work~\cite{BarceloFM23}: it relies on the equivalence between separability and regular colorability established there, and, as in~\cite[Section~4]{BarceloFM23}, it encodes the computations of "reversible Turing machines@reversible TMs" into "automatic graphs".
The idea of transferring the result to "visibly pushdown automata" originated with the authors.
Generative AI was also used to proofread the text for typos and grammatical errors.
All statements, proofs and references have been checked by the authors.
The authors take full responsibility for the content of the published article.

\section{Preliminaries}
\AP
We write $\intro*\1 n$ to denote $\set{1, \dotsc, n}$.
By ""graph"" we shall always mean a possibly infinite directed graph. 
We write $\intro*\vertex G$ ("resp" $\intro*\edges G$) to denote the set of vertices ("resp" edges) of a "graph" $G$.
We say that a set $S$ ""separates"" two sets $A$ and $B$ (or that $S$ is a \reintro{separator} of $A$ and $B$) if $A \subseteq S$ and $B \cap S = \emptyset$.
Two sets $A$ and $B$ are \AP""recursively separable"" if there exists a decidable set $S$ with $A \subseteq S$ and $B \cap S = \emptyset$.

We assume familiarity with ""regular languages"" and their various equivalent definitions.
\knowledgenewrobustcmd{\qacc}{\cmdkl{q_{\text{acc}}}}
\knowledgenewrobustcmd{\qrej}{\cmdkl{q_{\text{rej}}}}
\knowledgenewrobustcmd{\ACC}{\cmdkl{\mathrm{ACC}}}
\knowledgenewrobustcmd{\REJ}{\cmdkl{\mathrm{REJ}}}
""Turing machines"" (\reintro{TM}) are deterministic, have an accepting and a rejecting state, and are started on the empty tape; a machine \emph{halts} if it accepts or rejects.
We denote such a machine by $T=(Q,\Gamma,\tb,\delta,q_0,\qacc,\qrej)$, with transition function
\[\delta : 
    (Q \setminus \set{\qacc,\qrej})\times\Gamma 
        \to 
    Q \times \Gamma \times \set{-1,+1}.\] 
It starts in state $q_0$ on the blank tape ---whose blank symbol is denoted by $\tb \in \Gamma$--- with its head on the first cell; a step that would move the head to the left of the first cell is undefined, and the run then stops. 
We consider a ""configuration"" of a "TM" $T$ as above to be a word from $\Gamma^* (Q \times \Gamma) \Gamma^*$, which describes the content of the tape to the left of the head ($\Gamma^*$), the state of the machine with the letter under the head ($Q \times \Gamma$), and the content of the tape to the right of the head ($\Gamma^*$), up to erasing an infinite suffix of blank symbols. An ""initial configuration"" is any word from $(q_0,\tb)\tb^*$, and an ""accepting configuration"" ("resp" ""rejecting configuration"") is a word from $\Gamma^* (\set\qacc \times \Gamma)\Gamma^*$ ("resp" $\Gamma^* (\set\qrej \times \Gamma)\Gamma^*$). 
\knowledgenewrobustcmd{\transTM}[1][T]{\mathrel{\cmdkl{\to_{#1}}}}
A ""transition"" $c \intro*\transTM c'$ between "configurations" holds if
\begin{itemize}
    \item (move right) $c = u (p,s) s'' v$, $\delta(p,s) = (q,s',+1)$, and $c'=us'(q,s'')v$, or
    \item (move left) $c = u s'' (p,s)  v$, $\delta(p,s) = (q,s',-1)$, and $c'=u(q,s'')s'v$.
\end{itemize}
We will further assume that there are no "transitions" of $T$ leading to the initial state $q_0$ (this is without any loss of generality, by duplicating the initial state).
\knowledgenewrobustcmd{\Conf}{\cmdkl{\textit{Conf}}}
\knowledgenewrobustcmd{\Init}{\cmdkl{\textit{Init}}}
\knowledgenewrobustcmd{\Acc}{\cmdkl{\textit{Acc}}}
\knowledgenewrobustcmd{\Reach}{\cmdkl{\textit{Reach}}}
\AP
We say that $T$ is ""reversible@reversible TM"" if, further, $\transTM$ is a partial injective function.

\AP The ""reachable configurations"" are all "configurations" that are reachable via "transitions" from an "initial configuration". 
Note that the sets $\intro*\Conf$, $\intro*\Init$, $\intro*\Acc$ of (initial/accepting) "configurations" are "regular languages", while the set $\intro*\Reach$ of "reachable configurations" may not be.

We say that $T$ ""accepts"" ("resp" ""rejects"") if it has a "reachable@reachable configuration" "accepting configuration" ("resp" "reachable@reachable configuration" "rejecting configuration"). 
"Reversible TMs" are Turing-complete, and Bennett's construction \cite{Bennett1973Logical}, transforming a "TM" $T$ into a "reversible TM" $\hat T$, preserves acceptance/rejection and the fact that there are no $\transTM$-predecessors of "initial configurations".
A classic result for "Turing machines" states that the classes of "accepting@accepts" and "rejecting@rejects" "TMs" are not "recursively separable". 
In view of the above, the same holds for "reversible TMs".
We let $\intro*\ACC$ and $\intro*\REJ$ be the sets of "reversible TMs" that "accept" ("resp" "reject"), and note that $\ACC \cap \REJ = \emptyset$.
\begin{lemma}\label{lem:acc-rej-nonrecsep}
    The sets $\ACC$ and $\REJ$ are not "recursively separable".
\end{lemma}

\section{Separating Classes of Automatic Graphs}
\label{sec:autgraphs}

For a finite alphabet $\A$, we write $\A_\bot$ to denote the extension of $\A$ with a fresh symbol $\bot$. 
\knowledgenewrobustcmd{\wtimes}{\cmdkl{\otimes}}
\AP
Given a pair $(w_1,w_2) \in \A^* \times \A^*$, we write $w_1 \intro*\wtimes w_2$ for the word over the alphabet $\A_\bot \times \A_\bot$ that is obtained by first padding the shorter word with $\bot$'s until both words are of the same length, and then reading the two words synchronously as if they were a single word over an alphabet of pairs. For example, if $w_1 = aaba$ and $w_2 = aa$, then 
$w_1 \otimes w_2 = (a,a)(a,a)(b,\bot)(a,\bot)$. 
For any relation $R \subseteq \A^* \times \A^*$, let us write
\knowledgenewrobustcmd{\lotimes}[1]{\cmdkl{\otimes}#1}%
\AP
$\intro*\lotimes R$ to denote $\lotimes R \ \defeq \ \set{u \otimes v \mid (u,v) \in R} \ \subseteq \ (\A_\bot \times \A_\bot)^*$.
We say that 
$R \subseteq \A^* \times \A^*$ is an ""automatic relation"" if{f} $\lotimes R$ is a "regular language". 
We say that $R$ is ""length-preserving"" if $|w|=|w'|$ for every $(w,w') \in R$---note that in such a case the symbol $\bot$ is not needed to represent $\lotimes R$.
\begin{observation}
	For any partial run of a Turing machine,
	there is one representation of it as a sequence of words over
	$\Conf$ that is "length-preserving".
    Moreover, the sets of (initial, accepting, rejecting) "configurations" are "regular languages".
\end{observation}

\AP
A "graph" $G$ is ""automatic@automatic graph"" if its vertices are words over a finite alphabet $\A$, the set of vertices $\vertex G$ is a "regular language", and the set of edges $\edges G$ is an "automatic relation". We say that $G$ is \reintro{length-preserving} if $\edges G$ is "length-preserving".
We shall sometimes write $\intro*\AutGraph{V}{E}$ to denote an "automatic graph" $G$ with $\vertex{G} = V$ and $\edges{G}=E$.

\AP
By a ""coloring"" of a graph $G$ we mean the standard graph notion of (proper) coloring, that is, a function $\lambda : \vertex G \to \Nat$ such that for every pair of adjacent vertices $u,v$ we have $\lambda(u) \neq \lambda(v)$.
\knowledgenewrobustcmd{\chrom}{\cmdkl{\chi}}
The ""chromatic number"" $\intro*\chrom(G)$ of $G$ is the minimum image size among all "colorings", or $\infty$ if there is no "coloring" with finite image.
A "coloring" $\lambda$ of a "graph" $G$ is a ""$k$-coloring"" ("resp" ""finite coloring"") if its image size $|Im(\lambda)|$ is at most $k$ ("resp" finite). 
If, further, $G$ is "automatic@automatic graph" and $\lambda^{-1}(c)$ is a "regular language" for every $c \in Im(\lambda)$, we say that $\lambda$ is a ""regular $k$-coloring"" ("resp" ""regular finite coloring"").
A "graph" $G$ is ""$k$-colored"" ("resp" ""regular $k$-colored"") if it admits a "$k$-coloring" ("resp" "regular $k$-coloring").

The main result of this section (and this paper) is:
\begin{theorem}\label{thm:2rc-infchrom-nonrecsep}
The class of "regular $2$-colored" "automatic graphs" and the class of "automatic graphs" with infinite "chromatic number" are not "recursively separable".
This holds even when restricting the classes to be "length-preserving".
\end{theorem}
    Let $T= (Q,\Gamma,\tb,\delta,q_0,\qacc,\qrej)$ be a "reversible TM".
    We build a "length-preserving" "automatic graph" $\GT$ such that 
    \begin{enumerate}
        \item \label{it:2rc-infchrom-nonrecsep:1} $\GT$ has infinite "chromatic number" if $T \in \ACC$, and
        \item \label{it:2rc-infchrom-nonrecsep:2} $\GT$ has a "regular $2$-coloring" if $T \in \REJ$.
    \end{enumerate}
    The statement of \Cref{thm:2rc-infchrom-nonrecsep} then follows from these properties and \Cref{lem:acc-rej-nonrecsep}.
    We next define the "automatic graph" $\GT$---from which it follows that it is computable---and we prove \Cref{it:2rc-infchrom-nonrecsep:1,it:2rc-infchrom-nonrecsep:2}, which concludes the proof.

    \paragraph{Definition of $\GT$.}
    \knowledgenewrobustcmd{\AGT}{\cmdkl{\A}}
    We work with an alphabet $\intro*\AGT \defeq \set{\psymb} \cup \Gamma \cup (Q \times \Gamma)$, and with a set of vertices $\vertex{\GT} = \psymb^* (\Conf \; \psymb^+)^+ \, \psymb^*$. 
    The edge relation $\edges{\GT}$ is defined as the set of all pairs $(x,y)$ such that
    \begin{align}
    \begin{array}{rllllllllll}
        x &=\quad \psymb^n &\psymb^{|c_0|} &\psymb^{n_1}   & c_1 &\psymb^{n_2} & \dotsb & c_{k-1} &\psymb^{n_k} & c_k        & \psymb^m\\[1ex]
        y &=\quad \psymb^n &c_0 &\psymb^{n_1}     & c'_1 &\psymb^{n_2}     & \dotsb & c'_{k-1} &\psymb^{n_k} & \psymb^{|c_k|}  & \psymb^m
    \end{array}
    \tag{$\dag$}
    \label{eq:GT-edge}
    \end{align}
    where $c_0$ is an "initial configuration", $c_k$ an "accepting configuration", $c_i \transTM c'_i$ for every $i \in \1{k-1}$, $n \geq 0$, and $m,k,n_1,\dotsc, n_k >0$.
    Observe that $\edges\GT$ is "automatic@automatic relation" and "length-preserving".
    
    \knowledgenewrobustcmd{\Gkn}[2]{\cmdkl{\mathrm{G}^{#1}_{#2}}}
    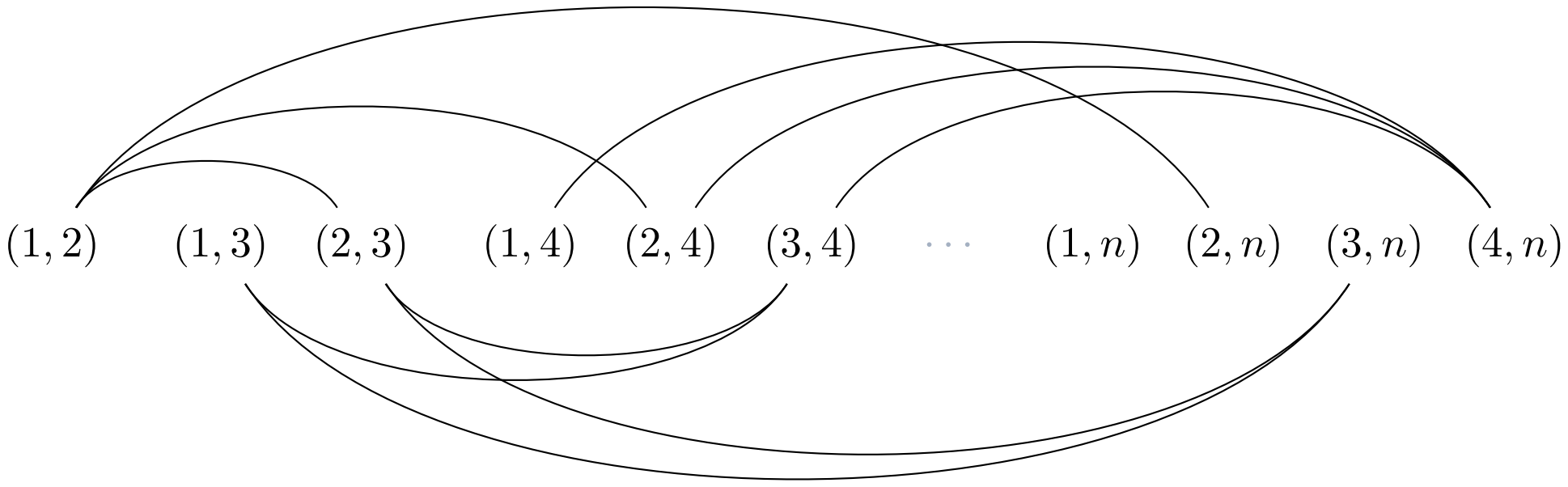
\begin{figure}[htb]
        \centering
        \begin{tikzpicture}[font=\small, xscale=1.15]
	\foreach \x/\y/\p in {1/2/0, 1/3/1.2, 2/3/2.2, 1/4/3.4, 2/4/4.4, 3/4/5.4, 1/n/7.4, 2/n/8.4, 3/n/9.4, 4/n/10.4} {
		\node (\x\y) at (\p,0) {$(\x,\y)$};
	}
	\node[cGrey] at (6.4,0) {$\cdots$};
	\foreach \s in {23,24,2n} { \draw (\s) to[out=120, in=60, looseness=.8] (12); }
	\foreach \s in {34,3n} \foreach \t in {13,23} { \draw (\s) to[out=-120, in=-60, looseness=.8] (\t); }
	\foreach \t in {14,24,34} { \draw (4n) to[out=120, in=60, looseness=.8] (\t); }
\end{tikzpicture}
        \caption{
            \AP\label{fig:shift-graph}
            The "shift graph" for $k=2$ and some $n > 4$.
        }
    \end{figure}

    \begin{lemma}[\Cref{it:2rc-infchrom-nonrecsep:1}] $\GT$ has infinite "chromatic number" if $T \in \ACC$.
    \end{lemma}
    \begin{proof}
        Consider an accepting run from an "initial configuration" $c_1 \transTM \dotsb \transTM c_k$ 
		and let $\ell$ be such that 
        $\ell - 1 = |c_1|=\dotsb = |c_k|$.
        We show that for any fixed $n > k$, $\GT$ contains (as a subgraph) the graph $\Gkn k n$ whose vertices are all $k$-tuples $(n_1, \dotsc, n_k)$  with $1 \leq n_1 < \dotsb < n_k \leq  n$ and in which there is an edge from $(n_2, \dotsc, n_{k+1})$ to $(n_1, \dotsc, n_{k})$ for every $1 \leq n_1 < \dotsb < n_{k+1}\leq n$.
        The underlying undirected graph of $\Gkn k n$ is known as a ""shift graph"" (see \Cref{fig:shift-graph}), and for any fixed $k$, the "chromatic number" of $\Gkn k n$ is known to grow to infinity when $n \to \infty$ \cite{ErdosHajnal1966}.
        
        \newcommand{\segi}[1]{\ensuremath{\sigma_{#1}}}
        We first explain the intuition on how to find
		$\Gkn k n$ as a subgraph of $\GT$.
		We allocate a word from $\AGT^*$ of length $n\ell$, divided into $n$ segments $\segi 1, \dotsc, \segi n$ of length $\ell$, and for every vertex $v$ representing $(n_1,\dotsc, n_k)$ we place the configuration $c_i$ in the $n_i$-th segment $\segi{n_i}$. The remaining untouched part of the tape is filled with $\psymb$.
        As an example, suppose $k=3$, $n=9$ and we have two vectors $(3,6,7)$ and $(1,3,6)$ which are adjacent in $\Gkn 3 9$; this is represented in $\GT$ by the following two adjacent vertices $v_{(3,6,7)}$ and $v_{(1,3,6)}$ of $\AGT^{n\ell}$:
        \begin{center}
        \newcommand{\verttrans}{\rotatebox[origin=c]{-90}{$\,\,\transTM\,$}\,\,\,\,\,\,}
        \newcommand{\sidelines}[1]{\multicolumn{1}{|c|}{#1}}
        \newcommand{\sidelinesn}[1]{#1}
        \noindent
        \begin{tabular}{r c c c c c c c c c }
            &\sidelinesn{\segi 1} & \sidelinesn{\segi 2} & \sidelinesn{\segi 3} & \sidelinesn{\segi 4} & \sidelinesn{\segi 5} & \sidelinesn{\segi 6} & \sidelinesn{\segi 7} & \sidelinesn{\segi 8} & \sidelinesn{\segi 9} \\[1ex]
        $v_{(3,6,7)}=$&\sidelines{$\psymb \dotsb \psymb$} & \sidelines{$\psymb \dotsb \psymb$} & \sidelines{$c_1 \psymb$} & \sidelines{$\psymb \dotsb \psymb$} & \sidelines{$\psymb \dotsb \psymb$} & \sidelines{$c_2 \psymb$} & \sidelines{$c_3 \psymb$} & \sidelines{$\psymb \dotsb \psymb$} & \sidelines{$\psymb \dotsb \psymb$} \\
        &&&\verttrans&&&\verttrans
        \\
        $v_{(1,3,6)}=$&\sidelines{$c_1 \psymb$} & \sidelines{$\psymb \dotsb \psymb$}  & \sidelines{$c_2 \psymb$} & \sidelines{$\psymb \dotsb \psymb$} & \sidelines{$\psymb \dotsb \psymb$} & \sidelines{$c_3 \psymb$} & \sidelines{$\psymb \dotsb \psymb$} & \sidelines{$\psymb \dotsb \psymb$} & \sidelines{$\psymb \dotsb \psymb$} 
        \end{tabular}    
        \end{center}
        Observe that indeed $(v_{(3,6,7)},v_{(1,3,6)}) \in \edges\GT$ assuming $k=3$, since $c_3$ is "accepting@accepting configuration".

        Now concretely, we define each vertex $v_{\bar n}$ with $\bar n = (n_1 < \dotsb < n_k)$ as
        \[
            v_{\bar n}  = \psymb^{\ell (n_1-1)} c_1 \, \psymb^{1+\ell((n_2-1)-n_1)} \dotsb  c_{k-1} \psymb^{1+\ell((n_k-1)-n_{k-1})}c_k \psymb^{1+\ell(n-n_k)}.
        \]
        Note that $\bar n \mapsto v_{\bar n}$ is an injective mapping. It follows that the subgraph of $\GT$ induced by $\set{v_{(n_1,\dotsc, n_k)} : 1\leq n_1 < \dotsb < n_k \leq n}$ contains $\Gkn k n$ and thus that $\chrom(\GT) = \infty$.
    \end{proof}

    \begin{lemma}[\Cref{it:2rc-infchrom-nonrecsep:2}] $\GT$ has a "regular $2$-coloring" if $T \in \REJ$.
    \end{lemma}
    \begin{proof}
        First observe that for every edge $(x,y)$ of the form \eqref{eq:GT-edge}, if $x$ contains $k' \leq k$ "reachable configurations" then $y$ contains $k'+1$ "reachable configurations". Indeed, the last "configuration" of $x$ cannot be "reachable@reachable configuration" since it is "accepting@accepting configuration" and $T \in \REJ$, the first "configuration" of $y$ is "reachable@reachable configuration" since it is "initial@initial configuration", and each remaining configuration is reachable "iff" its $\transTM$-successor is reachable, by injectivity of $\transTM$ and the fact that there are no $\transTM$-predecessors of "initial configurations".

        Further, the set of "reachable configurations" is a "regular language": if $c_0 \transTM \dotsb \transTM c_n$ is a run reaching a "rejecting configuration" $c_n$ from an "initial configuration" $c_0$, then the sets of "reachable@reachable configuration" and "unreachable configurations@reachable configuration" can be obtained,
		respectively, via the expressions:
        \knowledgenewrobustcmd{\reachexp}{\cmdkl{\textsf{r}}}
        \knowledgenewrobustcmd{\coReach}{\cmdkl{\overline{\reachexp}}}
        \AP
        \begin{align*}
            \intro*\reachexp &\defeq   
            \bigcup_{c \in \Reach, |c| \leq |c_0|} c \; \tb^* 
            &
            \intro*\coReach &\defeq \Conf \, \setminus \reachexp.
        \end{align*}

    It suffices then to color every vertex of $\GT$ with color 1 if it contains an even number of "reachable configurations", and with color 2 otherwise.
    Since every edge of $\GT$ connects vertices of different reachable-parity, this is a "coloring".
    Further, by regularity of $\Reach$, it is a "regular $2$-coloring":
    \begin{align*}
        \text{Color}_1 &= \psymb^* \, (\coReach\,\psymb^+)^* \, \Big((\coReach\,\psymb^+)^* \, \reachexp\,\psymb^+ \, (\coReach\,\psymb^+)^* \, \reachexp\,\psymb^+ \, (\coReach\,\psymb^+)^*\Big)^*  \, \psymb^* \,\,\,\cap\,\,\, \vertex\GT,\\
        \text{Color}_2 &= \vertex\GT \setminus \text{Color}_1.
        \qedhere
    \end{align*}
    \end{proof}

\subsection*{Implications of \Cref{thm:2rc-infchrom-nonrecsep}}

\AP
The ""regular colorability problem"" ("resp" ""regular $k$-colorability problem"") for "automatic graphs" is the problem of deciding, given an "automatic graph" $G$, whether it has a "finite coloring" ("resp" "$k$-coloring") that is "regular@regular $k$-coloring".

\begin{corollary}\label{cor:reg-col-pb-undec}
    The "regular colorability problem" is undecidable, even restricted to "length-preserving" "automatic graphs".
\end{corollary}
\begin{proof}
    The class of "automatic graphs" that have a "regular $k$-coloring" for some $k$ "separates" the class of "regular $2$-colored" "automatic graphs" and the class of "automatic graphs" with infinite "chromatic number"; hence, by \Cref{thm:2rc-infchrom-nonrecsep}, it cannot be decidable.
\end{proof}

\begin{corollary}\label{k-coloring-undecidable}
    For every $k\geq 2$, the problems of testing whether an "automatic graph"
    \begin{enumerate}
        \item  has a "regular $k$-coloring";\footnote{This was also shown in the conference version \cite[Theorem 3.1-3]{BarceloFM23} of this work, using an independent proof tailored specifically to "regular $k$-coloring".}
        \item has a "$k$-coloring";\footnote{This was also shown in the (unpublished) thesis by K\"ocher \cite[Proposition 6.5]{Kocher}.} or
        \item has a "finite coloring"
    \end{enumerate}
    are all undecidable, even restricted to "length-preserving" "automatic graphs".
\end{corollary}
\begin{proof}
    Note that each of the classes 
    (i) of "regular $k$-colored" "automatic graphs", 
    (ii) of "$k$-colored" "automatic graphs" and 
    (iii) of "finitely colored@finite colored" "automatic graphs" 
    "separates" the class of those that are "regular $2$-colored" from the class of those with infinite "chromatic number". 
    The statement then follows from \Cref{thm:2rc-infchrom-nonrecsep}.
\end{proof}

Finally, we observe that the graphs $\GT$ built in the proof of \Cref{thm:2rc-infchrom-nonrecsep} yield a strengthening of this theorem, in which the colors are not only "regular languages" but \emph{star-free} languages.
Recall that a language is star-free if it can be obtained from finite languages by means of Boolean operations (including complement) and concatenation; equivalently, if it can be defined in first-order logic over finite words with the order relation on positions~\cite{McNaughtonPapert71}.
We say that a "coloring" $\lambda$ of an "automatic graph" is \emph{star-free} if $\lambda^{-1}(c)$ is a star-free language for every $c \in Im(\lambda)$.

\begin{proposition}\label{prop:star-free-coloring}
    The class of "automatic graphs" that have a star-free "$2$-coloring@$k$-coloring" and the class of "automatic graphs" with infinite "chromatic number" are not "recursively separable".
    This holds even when restricting the classes to be "length-preserving".
\end{proposition}
\begin{proof}
    Let $T$ be a "reversible TM".
    By \Cref{it:2rc-infchrom-nonrecsep:1} and \Cref{lem:acc-rej-nonrecsep}, it suffices to show that $\GT$ has a star-free "$2$-coloring@$k$-coloring" if $T \in \REJ$.
    The "regular $2$-coloring" used to prove \Cref{it:2rc-infchrom-nonrecsep:2} is not star-free, since it counts modulo two: if $c$ is an "initial configuration", then the color of the vertex $(c\,\psymb)^n$ depends on the parity of $n$.
    We therefore use a different "coloring".

    For every $t \in \Nat$, let $R_t$ be the set of all "configurations" $c_t$ for which there is a run $c_0 \transTM c_1 \transTM \dotsb \transTM c_t$ starting from an "initial configuration" $c_0$.
    By injectivity of $\transTM$, for every $c \transTM c'$ and every $t \in \Nat$,
    \begin{align}
        c \in R_t \quad\text{if, and only if,}\quad c' \in R_{t+1}.
        \tag{$\ddag$}
        \label{eq:star-free-age}
    \end{align}
    Since there are no $\transTM$-predecessors of "initial configurations", it follows that the sets $R_t$ are pairwise disjoint.
    Assume now that $T \in \REJ$, and let $c_0 \transTM \dotsb \transTM c_n$ be a run reaching a "rejecting configuration" $c_n$ from an "initial configuration" $c_0$.
    As for the set of "reachable configurations" in the proof of \Cref{it:2rc-infchrom-nonrecsep:2}, we have $R_t = \bigcup_{c \in R_t,\, |c| \leq |c_0|} c \, \tb^*$ for every $t \in \Nat$.
    Since there are finitely many "configurations" of length at most $|c_0|$, every $R_t$ is a finite union of languages of the form $c \, \tb^*$, and hence it is star-free; moreover, since the sets $R_t$ are pairwise disjoint, there is $M \in \Nat$ such that $R_t = \emptyset$ for every $t > M$.

    Given a vertex $x$ of $\GT$, let $x_1, \dotsc, x_k$ be the "configurations" occurring in $x$, from left to right, and let $p(x)$ be the largest $j \in \set{0, \dotsc, k}$ such that $x_i \in R_{i-1}$ for every $i \in \1 j$.
    Note that $p(x) \leq M+1$.
    We claim that $p(y) = p(x)+1$ for every edge $(x,y)$ of $\GT$.
    Indeed, if $(x,y)$ is of the form \eqref{eq:GT-edge}, then the "configurations" of $x$ are $c_1, \dotsc, c_k$ and those of $y$ are $c_0, c'_1, \dotsc, c'_{k-1}$.
    We have $c_0 \in R_0$ and, by \eqref{eq:star-free-age}, $c'_i \in R_i$ "iff" $c_i \in R_{i-1}$, for every $i \in \1{k-1}$; hence $p(y) = \min(p(x),k-1)+1$.
    Moreover, $p(x) \leq k-1$, because $c_k$ is "accepting@accepting configuration" and thus, since $T \in \REJ$, it is not "reachable@reachable configuration".

    It follows that coloring every vertex $x$ of $\GT$ with the parity of $p(x)$ yields a "$2$-coloring@$k$-coloring".
    This "coloring" is star-free.
    Indeed, for every $j \in \set{1, \dotsc, M+1}$, the set of all vertices $x$ such that $p(x) \geq j$ is
    \[
        \vertex\GT \;\cap\; \psymb^* \, R_0 \, \psymb^+ \, R_1 \, \psymb^+ \dotsb R_{j-1} \, \psymb^+ \, \AGT^*,
    \]
    and $\vertex\GT$ is star-free: a word is a vertex of $\GT$ "iff" its last letter is $\psymb$, it contains a letter of $Q \times \Gamma$, and each one of its maximal $\psymb$-free factors contains exactly one letter of $Q \times \Gamma$ ---all of which are first-order definable properties.
    Hence, each one of these sets is star-free, and so are the two colors, which are Boolean combinations of them.
\end{proof}

As a consequence, \Cref{cor:reg-col-pb-undec,k-coloring-undecidable} also hold for star-free colorings instead of "regular@regular $k$-coloring" ones.
More generally, let $\+C$ be any class of languages that contains all star-free languages.
Then the class of "automatic graphs" that have a "finite coloring" ("resp" a "$k$-coloring", for a fixed $k \geq 2$) all of whose colors belong to $\+C$ "separates" the two classes of \Cref{prop:star-free-coloring}, and hence it is undecidable, even restricted to "length-preserving" "automatic graphs".

\section{Separating Automatic Relations}

\paragraph*{Preliminaries.}
A (binary) \emph{relation} over a finite alphabet $\A$ is a subset of $\A^* \times \A^*$.
\AP
""Recognizable relations@recognizable relations"" ($\intro*\REC$) are the finite unions of products $L \times L'$ of "regular languages" $L,L' \subseteq \A^*$.\footnote{Equivalently, "recognizable relations" can be seen as those accepted by multi-head automata whose first and second heads have a bounded number of phases, or alternatively as the languages recognized via finite monoids, by Mezei's Theorem.}
"Automatic relations@automatic relations" ($\intro*\AUT$), as defined in the previous section, are the relations $R$ such that $\lotimes R$ is a "regular language".
We have $\REC \subsetneq \AUT$.
These notions extend to relations of arbitrary arity.

We always assume that an "automatic relation" $R$ is given by a finite automaton for $\lotimes R$, and that an "automatic graph" is given by a finite automaton for its set of vertices together with one for its set of edges.
Recall that "automatic relations" are effectively closed under first-order definable operations~\cite{KhoussainovNerode95,BlumensathGradel00}.
In particular, they are closed under union, under inverse, and under composition, that is, if $R$ and $R'$ are "automatic relations" then so is $\set{(u,w) : (u,v) \in R \text{ and } (v,w) \in R' \text{ for some } v \in \A^*}$; moreover, the image $R[L] = \set{v : (u,v) \in R \text{ for some } u \in L}$ of a "regular language" $L$ under an "automatic relation" $R$ is a "regular language".

\AP
For two classes $\+C_1$, $\+C_2$ of relations or languages, the $\+C_1/\+C_2$ ""separability problem"" is the problem of deciding, given two relations $R,R' \in \+C_1$, whether there is a relation $S \in \+C_2$ such that $R \subseteq S$ and $S \cap R' = \emptyset$ ("ie", whether there is a relation of $\+C_2$ that "separates" $R$ from $R'$).
In this section we focus on the $\AUT/\REC$ "separability problem", where the two input relations are "automatic@automatic relations" and the "separator@separates" is required to be "recognizable@recognizable relation".

\paragraph*{Bridging Colorability of Graphs with Separability of Relations.}
We establish a connection between the $\AUT/\REC$ "separability problem" and the "regular colorability problem" studied in the previous section.
Concretely, we show that the $\AUT/\REC$ "separability problem" for binary "automatic relations" is equivalent, under polynomial-time reductions, to the "regular colorability problem".
\AP Moreover, we introduce a hierarchy $(\kREC)_{k > 0}$ of "recognizable relations" so that the "regular $k$-colorability problem" reduces to the $\AUT/\kREC$ "separability problem".

\knowledgenewrobustcmd{\Id}{\cmdkl{\mathit{Id}}}
\AP
More concretely, let $\intro*\kREC$ be the class of relations expressed by unions of products of $k$ "regular languages" which form a partition, that is (in the binary case), relations of the form $(L_{i_1} \times L_{j_1}) \cup \dotsb \cup (L_{i_\ell} \times L_{j_\ell})$, with $i_1,j_1,\hdots,i_\ell, j_\ell \in \1 k$, for some regular partition $L_1, \dotsc, L_{k}$ of $\A^*$ and $\ell \in \Nat$.
\AP
Note that $\REC = \bigcup_k \kREC$.
\AP%
Let us denote by $\intro*\Id$ the identity relation (on any implicit alphabet). Observe that $\Id$ is "automatic@automatic relation" and "length-preserving" but not "recognizable@recognizable relation".

\begin{theorem}\label{thm:reg-colorability-equiv-separability}
    There are polynomial-time reductions: 
    \begin{enumerate}
        \item from the $\AUT/\REC$ "separability problem" to the "regular colorability problem"; 
        \item from the "regular colorability problem" to the $\AUT/\REC$ "separability problem"; and
        \item from the "regular $k$-colorability problem" to the $\AUT/\kREC$ "separability problem", for every $k > 0$.
    \end{enumerate}
    Further, the last two reductions are such that the second relation in the instance of the "separability problem" is the identity $\Id$.  
\end{theorem}
\begin{proof}
   We start with the last two reductions.
    Given an "automatic graph" $G=\AutGraph{L}{E}$ with $\vertex G = L$ and $\edges G = E$ over an alphabet $\A$, consider the instance $R_1,R_2$ for the $\AUT/\REC$ "separability problem", where 
    $R_1 = E$ and $R_2 = \Id$. 
    If $G=\AutGraph{L}{E}$ has a "regular $k$-coloring" via the colors $V_1, \dotsc, V_k$, then the $\kREC$ relation
    $\bigcup_{i \neq j} V_i \times V_j$ "separates" $R_1$ and $R_2$.
    Conversely, if a $\kREC$ relation $R \subseteq \A^* \times \A^*$ on the partition $V_1 \dcup \dotsb \dcup V_k = \A^*$ "separates" $R_1$ and $R_2$, then $\bigcup_{i \neq j} V_i \times V_j$ also "separates" $R_1$ and $R_2$, and this implies that $V_1, \dotsc, V_k$ is a $k$-coloring for $\AutGraph{\A^*}{E}$.

\AP For the first reduction, let us introduce some terminology.
Given two relations $R_1,R_2$ over $\A^*$, say that $u \in \A^*$ is ""compatible"" with
$u' \in \A^*$ when for all words $v \in \A^*$:
\begin{center}
    \intro*\compL: $(u,v) \in R_1 \Rightarrow (u',v) \not\in R_2$%
    ,\hphantom{\quad and \quad}
    \intro*\compR: $(v,u) \in R_1 \Rightarrow (v,u') \not\in R_2$,\\
    \intro*\compLpr: $(u',v) \in R_1 \Rightarrow (u,v) \not\in R_2$%
    \hphantom{,}\quad and \quad
    \intro*\compRpr: $(v,u') \in R_1 \Rightarrow (v,u) \not\in R_2$.
\end{center}
\AP
Define the ""incompatibility graph"" $\intro*\incompGraph{R_1}{R_2}$
as the graph whose vertices are all words of $\A^*$,
with an edge from $u$ to $v$ whenever $u$ is not "compatible" with $v$.
Note that $\incompGraph{R}{\Id}$ is (the symmetric closure of) the graph $\AutGraph{\A^*}{R}$.
We next present a less trivial example of an "incompatibility graph".
\begin{example}
   \AP\label{ex:equal_length_plusone}
   Let $\A = \{a,b\}$, let $R_1$ be the equal-length relation,
   and let
   \[
       R_2 = \{(u, ua) \mid u \in \A^*\} \cup \{(u, ub) \mid u \in \A^*\}.
   \]
   Then, $u$ is "incompatible" with $u'$ if $|u| = |u'|+1$ (this is given by \compL~or \compR),
   or if $|u'| = |u|+1$ (this is given by \compLpr~or \compRpr).
   $R_2$ and the "incompatibility graph" are depicted in \Cref{fig:equal_length_plusone}.
   
   Note that $R_1$ and $R_2$ are separable by the "recognizable relation"
   $S$ consisting of all pairs $(u,v)$ such that $|u|$ and $|v|$ have the same parity.
   Moreover, $\incompGraph{R_1}{R_2}$ is "regular $2$-colorable", the two colors being
   the words of even and odd length.
\end{example}

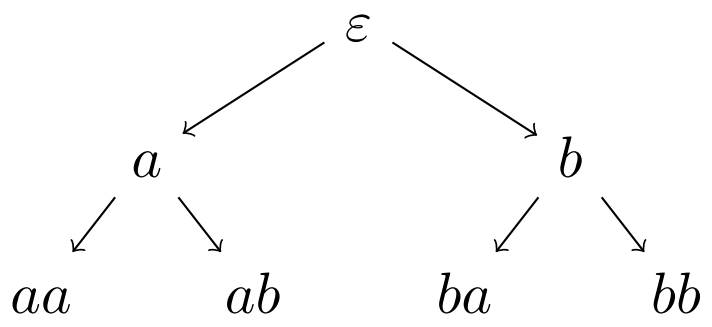
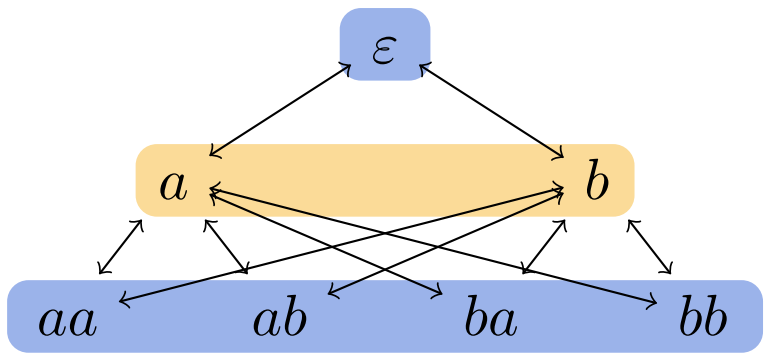
\begin{figure}[htb]
   \centering%
   \begin{subfigure}[b]{.4\textwidth}
       \centering
       \begin{tikzpicture}[>={Classical TikZ Rightarrow},
	level distance=.9cm,
	level 1/.style={sibling distance=2.8cm},
	level 2/.style={sibling distance=1.4cm},
	level 3/.style={sibling distance=.7cm},
	edge from parent/.style={draw,->}]
	\node (t) {$\varepsilon\vphantom{b}$}
		child {node {$a\vphantom{b}$}
			child {node {$aa\vphantom{b}$}
			}
			child {node {$ab$}
			}
		}
		child {node {$b$}
			child {node {$ba$}
			}
			child {node {$bb$}
			}
		};
\end{tikzpicture}
       \caption{The relation $R_2$.}
   \end{subfigure}
   \hspace{1cm}
   \begin{subfigure}[b]{.4\textwidth}
       \centering
       \begin{tikzpicture}[>={Classical TikZ Rightarrow},
	level distance=.9cm,
	level 1/.style={sibling distance=2.8cm},
	level 2/.style={sibling distance=1.4cm},
	level 3/.style={sibling distance=.7cm},
	edge from parent/.style={}]
	\fill[rounded corners, fill=cBlue, opacity=.5]
		(-2.5,-2.05) rectangle (2.5,-1.57)
		(-.3,-0.25) rectangle (.3,0.23);
	\fill[rounded corners, fill=cYellow, opacity=.5]
		(-1.65,-1.15) rectangle (1.65,-0.67);
	\node (eps) {$\varepsilon\vphantom{b}$}
		child {node (a) {$a\vphantom{b}$}
			child {node (aa) {$aa\vphantom{b}$}
			}
			child {node (ab) {$ab$}
			}
		}
		child {node (b) {$b$}
			child {node (ba) {$ba$}
			}
			child {node (bb) {$bb$}
			}
		};
	\draw[<->] (eps) edge (a)
		(eps) edge (b)
		(a) edge (aa)
		(a) edge (ab)
		(a) edge (ba)
		(a) edge (bb)
		(b) edge (aa)
		(b) edge (ab)
		(b) edge (ba)
		(b) edge (bb);
\end{tikzpicture}
       \caption{Incompatibility graph $\incompGraph{R_1}{R_2}$ and its "regular $2$-coloring".}
   \end{subfigure}
   \caption{\AP\label{fig:equal_length_plusone}Automatic graphs of \Cref{ex:equal_length_plusone}, restricted to words of length at most 2.}
\end{figure}
\begin{lemma}\label{lem:incomp-is-automatic}
      If $R_1$ and $R_2$ are "automatic@automatic relation", then so is $\incompGraph{R_1}{R_2}$.
    Moreover, we can build an automaton for $\incompGraph{R_1}{R_2}$ in polynomial time in the size of the automata for $R_1$ and $R_2$.
\end{lemma}
\begin{proof}
  By definition, the edge relation of $\incompGraph{R_1}{R_2}$ can be written as
	$R_{\neg\compL} \cup R_{\neg\compLpr} \cup R_{\neg\compR} \cup R_{\neg\compRpr}$, where:
	\begin{align*}
        R_{\neg\compL} &\defeq \big\{ (u,u') \in \A^* \times \A^* \;\big\vert\; \exists v \in \A^*,\; (u,v) \in R_1 \land (u',v) \in R_2 \big\} \text{,}\\
        R_{\neg\compLpr} &\defeq \big\{ (u,u') \in \A^* \times \A^* \;\big\vert\; \exists v \in \A^*,\; (u',v) \in R_1 \land (u,v) \in R_2 \big\} \text{,}\\
        R_{\neg\compR} &\defeq \big\{ (u,u') \in \A^* \times \A^* \;\big\vert\; \exists v \in \A^*,\; (v,u) \in R_1 \land (v,u') \in R_2 \big\} \text{, and}\\
        R_{\neg\compRpr} &\defeq \big\{ (u,u') \in \A^* \times \A^* \;\big\vert\; \exists v \in \A^*,\; (v,u') \in R_1 \land (v,u) \in R_2 \big\}
    \end{align*}
    Observe that, starting from automata for $R_1$ and $R_2$, for each
	of the relations $R_{\neg\compL}$, $R_{\neg\compLpr}$, $R_{\neg\compR}$ and $R_{\neg\compRpr}$, we can build an automaton recognizing it
	using a product construction, which can be implemented in polynomial time.
    It then follows that we can build a polynomial-size automaton recognizing
    $\incompGraph{R_1}{R_2}$. This concludes the proof of \Cref{lem:incomp-is-automatic}.
\end{proof}

    \AP Given an instance $(R_1,R_2)$ of the $\AUT/\REC$ "separability problem", we
    reduce it to the "regular colorability problem" on its "incompatibility graph" $\incompGraph{R_1}{R_2}$.

    \proofcase{Left-to-right implication:} 
   Assume that there exists $S$ in $\kREC$ that "separates" $R_1$ from $R_2$.
    Then $S$ can be written as $(A_{i_1}\times A_{j_1}) \cup \cdots \cup (A_{i_\ell}\times A_{j_\ell})$, 
    where $(A_1,\hdots,A_k)$ is a partition of $\A^*$ into $k$ "regular languages".
   We define the color of a word $u \in \A^*$ as the unique $i \in \1 k$
    "st" $u \in A_i$. In other words, the coloring is simply $(A_1,\hdots,A_k)$. 

    This is indeed a proper coloring: if $u$ and $u'$ have the same color,
    we claim that $u$ is "compatible" with $u'$. Indeed, take any $v \in \A^*$: if $(u,v) \in R_1$,
    then $(u,v) \in S$, so $(u,v) \in A_{i_m}\times A_{j_m}$ for some $m$. But since $u$ has the same color 
    as $u'$, the fact that $u \in A_{i_m}$ implies $u' \in A_{i_m}$, and hence 
    $(u',v) \in A_{i_m}\times A_{j_m}\subseteq S$.
    But $S$ separates $R_1$ from $R_2$, and therefore $(u',v) \not\in R_2$. This tells us that \compL\ holds. 
    The other conditions hold by symmetry.
    We conclude that $(A_1,\hdots,A_k)$ defines
    a proper coloring of $\incompGraph{R_1}{R_2}$, and this coloring, with $k$ colors, is 
    "regular@regular $k$-coloring" since the $A_i$'s are "regular languages" by definition.

    \proofcase{Right-to-left implication:} Assume that $\incompGraph{R_1}{R_2}$ is regularly finitely colorable, say by
    $(A_1,\hdots,A_k)$. Then let $S$ be the union of all $S_i$'s where
    \begin{align*}
        S_{i} & \defeq \{(u,v) \mid u \in A_i \text{ and } (u',v) \in R_1 \text{ for some } u' \in A_i \}\\
&         \hphantom{\defeq~}\cup \{(u,v) \mid v \in A_i \text{ and } (u,v') \in R_1 \text{ for some } v' \in A_i \}.  
    \end{align*}
    Since $(A_1,\hdots,A_k)$ covers every node of $\incompGraph{R_1}{R_2}$, we get $R_1 \subseteq S$.
    Moreover, we claim that $R_2 \cap S = \emptyset$. Indeed, if $(u,v) \in S$,
    then $(u,v) \in S_{i}$ for some $i$. It either means that \proofcase{1}
    $(u',v) \in R_1$ for some $u' \in A_i$, or \proofcase{2} $(u,v') \in R_1$
    for some $v' \in A_i$. In case \proofcase{1}, the fact that $u \in A_i$ implies that $u$ and $u'$
    have the same color. Thus, $u$ must be "compatible" with $u'$ and hence
    $(u,v) \not\in R_2$ using \compLpr. The other case is symmetric.
    Therefore, $(u,v) \not\in R_2$, and thus $S$ separates $R_1$ from $R_2$.

    Finally,  $S$ is "recognizable@recognizable relation"; in fact, 
    $S = \bigcup_{i=1}^k \bigl( A_i \times R_1[A_i] \bigr) \cup \bigl( R_1^{-1}[A_i] \times A_i \bigr)$, 
    where for any set $X \subseteq \A^*$ we define $R_1[X]$ ("resp" $R_1^{-1}[X]$) as the set
    of $v\in \A^*$ ("resp" $u \in \A^*$) such that $(u,v) \in R_1$ for some $u \in X$
    ("resp" $v\in X$).
    Hence, $R_1$ and $R_2$ have a "separator@separates" in $\REC$. 
\end{proof}

\begin{corollary}[of \Cref{thm:reg-colorability-equiv-separability,cor:reg-col-pb-undec}]\label{cor:autrec-undec}
  The $\AUT/\REC$ "separability problem" is undecidable. 
  Undecidability holds even when the first input relation is "length-preserving" and the second is the identity.
\end{corollary}
In particular, \Cref{cor:autrec-undec} confirms our conjecture \cite[Conjecture 7.1]{BarceloFM23}.

\subsection*{Bounded Recognizable Relations}
We now focus on two other natural classes of bounded "recognizable relations", namely $\kREC$ and $\kPROD$.
\AP
For any $k$, $\intro*\kPROD$ is the subclass of $\REC$ consisting of unions of $k$ cross-products of regular languages (which is a subclass of $\kREC[2^{2k}]$).

First, observe that the $\AUT/\kREC[1]$ "separability problem" is trivially decidable, since the only possible "separator" is $\A^* \times \A^*$. However, for any other $k>1$, the problem is undecidable.

\begin{proposition}
	\AP\label{prop:undecidability-bounded-separability}
    The $\AUT/\kREC$ "separability problem" is undecidable, for every $k>1$.
\end{proposition}
\begin{proof}
This is a consequence of the reduction from the "regular $k$-colorability problem" of \Cref{thm:reg-colorability-equiv-separability}, combined with the undecidability of the latter for every $k>1$ by \Cref{k-coloring-undecidable}.
\end{proof}

On the $\kPROD$ hierarchy, we will find the same phenomenon. In particular, the case $k=1$ is also trivially decidable.

\begin{proposition}
    The $\AUT/\kPROD[1]$ "separability problem" is decidable.
\end{proposition}
\begin{proof}
    Given two "automatic relations" $R_1, R_2$, there exists $S \in \kPROD[1]$
    that "separates" $R_1$ from $R_2$ if and only if $\pi_1(R_1)\times \pi_2(R_1)$
    "separates" $R_1$ from $R_2$.
\end{proof}

As soon as $k>1$, the $\AUT/\kPROD$ "separability problem" becomes undecidable. This is a consequence of the following simple lemma.

\begin{lemma}
    A symmetric "automatic relation" $R$ and the identity $\Id$ have a "separator" in $\kPROD[2]$ "iff" they have one of the form $(A \times B) \cup (B \times A)$.
\end{lemma}
\begin{proof}
    Assume that $S \in \kPROD[2]$ "separates" $R$ from $\Id$.
    Then $R \subseteq S$, but since $R$ is symmetric, $R = R^{-1} \subseteq S^{-1}$,
    and hence $R \subseteq S \cap S^{-1}$.
    Moreover, since $S$ has empty intersection with $\Id$, so does $S \cap S^{-1}$.
    Hence, $S \cap S^{-1}$ "separates" $R$ from $\Id$.

    Since $S \in \kPROD[2]$, there exist regular languages $A_1,A_2,B_1,B_2 \subseteq \A^*$ such that
    $S = A_1 \times B_1 \cup B_2 \times A_2$.
    Note that $S \cap \Id = \emptyset$ yields $A_i \cap B_i = \emptyset$ for each $i \in \{1,2\}$.
    Finally:
    \begin{align*}
        S \cap S^{-1} &
        =
            \bigl( A_1 \times B_1 \cup B_2 \times A_2 \bigr)
            \cap \bigl( B_1 \times A_1 \cup A_2 \times B_2 \bigr) \\
        &
        =
            \bigl( (A_1 \times B_1) \cap (B_1 \times A_1) \bigr)
            \cup \bigl( (A_1 \times B_1) \cap (A_2 \times B_2) \bigr) \\
        &
        \hphantom{=\;} \cup \bigl( (B_2 \times A_2) \cap (B_1 \times A_1) \bigr)
            \cup \bigl( (B_2 \times A_2) \cap (A_2 \times B_2) \bigr) \\
        &
        =
            \bigl( \overbrace{(A_1 \cap B_1) \times (A_1 \cap B_1)}^{= \emptyset} \bigr)
            \cup \bigl( (A_1 \cap A_2) \times (B_1 \cap B_2) \bigr) \\
        &
        \hphantom{=\;} \cup \bigl( (B_1 \cap B_2) \times (A_1 \cap A_2) \bigr)
            \cup \bigl( \underbrace{(A_2 \cap B_2) \times (A_2 \cap B_2)}_{= \emptyset} \bigr)\\
        &
        = \bigl( (A_1 \cap A_2) \times (B_1 \cap B_2) \bigr)
            \cup \bigl( (B_1 \cap B_2) \times (A_1 \cap A_2) \bigr).\qedhere
    \end{align*}
\end{proof}

We can then establish the following: 
\begin{corollary}\AP\label{cor:2reg-2prod}
    A symmetric "automatic relation" $R$ and $\Id$ have a "separator" in $\kPROD[2]$ "iff" $\AutGraph{\A^*}{R}$ has a "regular $2$-coloring".
\end{corollary}
\begin{proof}
    It suffices to observe that, for any symmetric relation $R \subseteq \A^* \times \A^*$, we have that $A,B \subseteq \A^*$ is a coloring of $\AutGraph{\A^*}{R}$ if, and only if, $(A \times B) \cup (B \times A)$ "separates" $R$ from $\Id$.
\end{proof}

We can now easily show undecidability for the $\AUT/\kPROD[2]$ "separability problem" by reduction from the "regular $2$-colorability problem".
\begin{lemma}\AP\label{lem:aut-2prod-sep-undec}
    The $\AUT/\kPROD[2]$ "separability problem" is undecidable.
\end{lemma}
\begin{proof}
    By reduction from the "regular $2$-colorability problem" on "automatic graphs", which is undecidable by \Cref{k-coloring-undecidable}. Let $\AutGraph{L}{R}$ be an "automatic graph" and $\AutGraph{L}{R'}$ the symmetric closure of $\AutGraph{L}{R}$. It follows that $\AutGraph{L}{R'}$ is still "automatic@automatic graph" and that there is a "regular $2$-coloring" for $\AutGraph{L}{R'}$ "iff" there is a "regular $2$-coloring" for $\AutGraph{L}{R}$ (the same coloring in fact).
    Thus, by \Cref{cor:2reg-2prod}, $\AutGraph{L}{R}$ is "regular $2$-colorable" "iff"
    there is a $\kPROD[2]$ relation that "separates" $R'$ from $\Id$.
\end{proof}

Further, this implies undecidability for every larger $k$:
\begin{theorem}
    \AP\label{thm:kprod-undecidable}
    The $\AUT/\kPROD$ "separability problem" is undecidable, for every $k \geq 2$.
\end{theorem}
\begin{figure}[htb]
    \centering
    \scalebox{1.2}{
        \begin{tikzpicture}[>=stealth, use Hobby shortcut]
	\newcommand{\curveA}{(0,0) .. (.5,-.3) .. (2,2) .. (1.1,.8)}
	\newcommand{\curveB}{(.65,.9) .. (.55, 2) .. (-.1, 1.6) .. (-.9, 1.4) .. (-1.3, 1) .. (-1.1, .5) .. (0, 1) .. (.45, .9)};

	\draw[rounded corners=2pt, draw=cGrey, fill=cGrey, opacity=.5] (1.14,.85) rectangle (-.15,2.1);
	\draw[rounded corners=2pt, draw=cGrey, fill=cGrey, opacity=.5] (-.15,1.7) rectangle (-1.4,.4);

	\draw[
		closed,
		fill=cRed,
		draw=cRed,
		opacity=.5
	] \curveA;

	\draw[
		closed,
		fill=cBlue,
		draw=cBlue,
		opacity=.5
	] \curveB;

	\node[cRed, font=\small] at (1.5, -.6) {$R_2$};
	\node[cBlue, font=\small] at (-.7, 2) {$R_1$};
	\node[cGrey, font=\small] at (-1.65, 1.05) {$S$};
	
	\foreach \x in {0,...,2} {
		\coordinate (ca\x) at ($(3.75,1.25)+(.75*\x,0)$);
		\coordinate (cb\x) at ($(3.75,.5)+(.75*\x,0)$);
	}

	\draw[rounded corners=2pt, draw=cGrey, fill=cGrey, opacity=.5]
		($(ca0)+(0,-.1)$) rectangle ($(cb0)+(-.15,.1)$)
		($(ca1)+(0,-.1)$) rectangle ($(cb1)+(-.15,.1)$)
		($(ca2)+(0,-.1)$) rectangle ($(cb2)+(-.15,.1)$);
	\node[cGrey, font=\small, right] at (5.4, .875) {$S'\setminus S$};

	\foreach \x in {0,...,2} {
		\node[circle, fill, inner sep=1pt, outer sep=2pt] (a\x) at (ca\x) {};
			\node[above = 0cm of a\x, font=\small] {$a_{\x}$};
		\node[circle, fill, inner sep=1pt, outer sep=2pt] (b\x) at (cb\x) {};
			\node[below = 0cm of b\x, font=\small] {$b_{\x}$};
	}

	\foreach \x in {1,2} {
		\draw[<->, cRed] (a0) edge (b\x);
	}
	\foreach \x in {0,2} {
		\draw[<->, cRed] (a1) edge (b\x);
	}
	\foreach \x in {0,1} {
		\draw[<->, cRed] (a2) edge (b\x);
	}
	\foreach \x in {0,...,2} {
		\draw[->, cBlue, bend right=20] (a\x) edge (b\x);
		\draw[->, cRed, bend right=20] (b\x) edge (a\x);
	}

	\draw[<-, cRed] (1.44, 2.46) .. (1.64, 2.56) .. (2, 2.55) ..  ($(a0)+(-.2,0)$) .. ($(a0)+(-.08,0)$);
	\foreach \x in {1,2} {
		\draw[-, cRed] (1.45, 2.465) .. (1.64, 2.56) .. (2, 2.55) ..  ($(a\x)+(-.2,0)$) .. ($(a\x)+(-.08,0)$);
	}
	\node[circle, draw, inner sep=1pt, outer sep=1pt, fill=white] at (1.37, 2.45) {};
	\node[below=-2pt, font=\tiny, align=center] at (1.37, 2.45) {$u \in \A^*$};

	\foreach \x in {0,...,2} {
		\draw[<-, cRed] ($(b\x)+(-.08,-.05)$) .. ($(b\x)+(-.2,-.25)$) .. ($(b\x)+(-.3,-.7)$) .. (3.2, -.5) ..  (2.85, -.55) .. (2.65, -.55);
	}
	\node[circle, draw, inner sep=1pt, outer sep=1pt, fill=white] at (2.6, -.6) {};
	\node[below=-2pt, font=\tiny, align=center] at (2.6, -.6) {$v \in \A^*$};

\end{tikzpicture}
    }
    \caption{
        \AP\label{fig:2prod-to-kprod}
        Construction in the proof of \Cref{thm:kprod-undecidable} for $k = 5$. $S$ is depicted as the union of two (gray) rectangles since $S \in \kPROD[2]$.
        The relation $R'_1$ is obtained from $R_1$ (blue shape) by adding all blue edges,
        namely $(a_i, b_i)$ for $1\leq i \leq k-2$. The relation $R'_2$ is obtained from $R_2$ (red shape) by adding
        all red edges, namely every other edge involving a vertex $a_i$ or $b_i$.
        Finally, $S'$ (five gray rectangles) is obtained from $S$ by adding
        each $\{a_i\} \times \{b_i\}$.
    }
\end{figure}
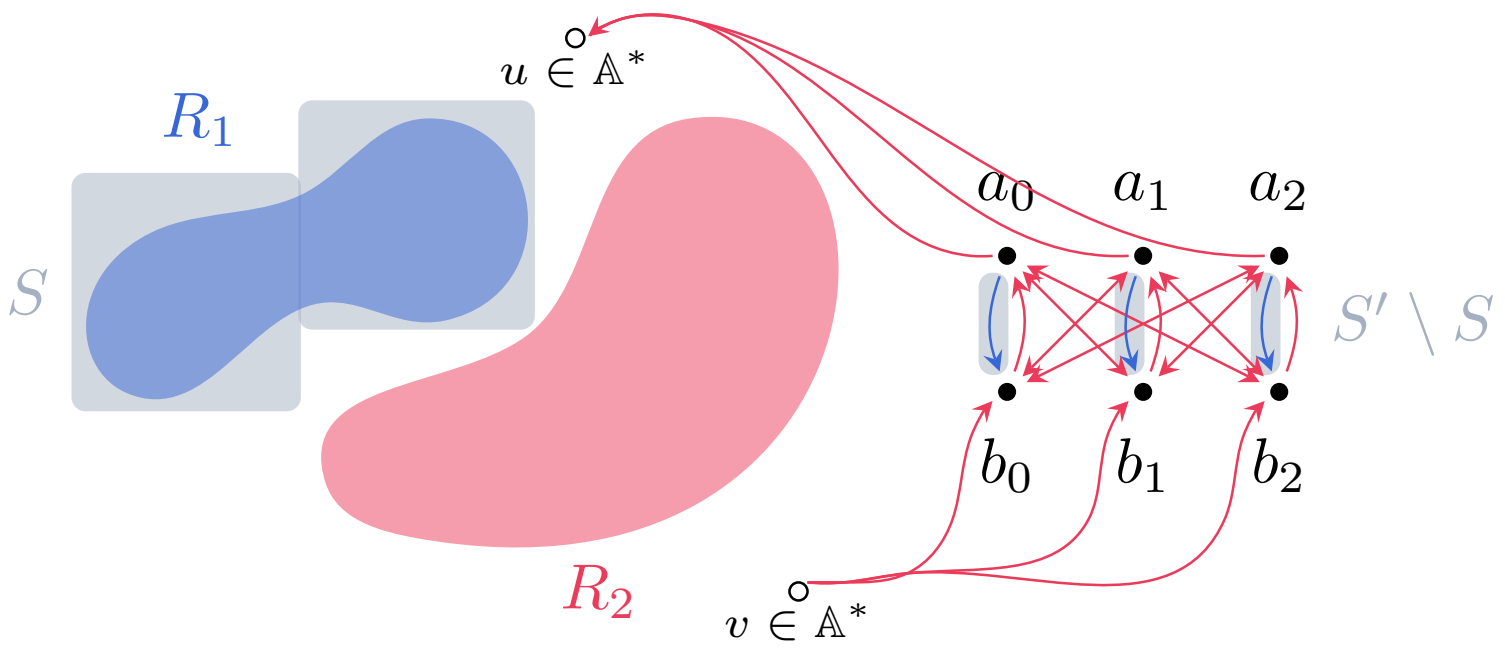

\begin{proof}
    The case $k=2$ is shown in \Cref{lem:aut-2prod-sep-undec}, so suppose $k>2$.
    The proof goes by reduction from the $\AUT/\kPROD[2]$ "separability problem". Let $R_1,R_2$ be a pair of "automatic relations" over an alphabet $\A$. Consider the alphabet extended with $2(k-2)$ fresh symbols $\A' = \A \dcup \set{a_1, \dotsc, a_{k-2}, b_1, \dotsc, b_{k-2}}$. We build "automatic relations" $R'_1,R'_2$ over $\A'$ such that $(R_1,R_2)$ is $\kPROD[2]$-"separable" over $\A$ "iff" $(R'_1,R'_2)$ is $\kPROD$-"separable" over $\A'$.

    Let $R'_1 = R_1 \dcup \set{ (a_i,b_i) : 1 \leq i \leq k-2}$ and 
    \begin{align*}
    R'_2 =  R_2 \dcup {}&\set{(a_i,w) : w \in \A^*, 1 \leq i \leq k-2} \dcup {}\\
                    &\set{(w,b_i) : w \in \A^*, 1 \leq i \leq k-2} \dcup {}\\
                    &\set{(a_i,b_j) : 1 \leq i,j \leq k-2, i \neq j} \dcup {}\\
                    &\set{(b_i,a_j) : 1 \leq i,j \leq k-2} \dcup {}\\
					&\set{(a_i,a_j) : 1 \leq i,j \leq k-2} \dcup {}\\
					&\set{(b_i,b_j) : 1 \leq i,j \leq k-2}.
    \end{align*}
    
    If $(R_1,R_2)$ has a $\kPROD[2]$ "separator" $S$, then $S \dcup \set{(a_i,b_i) : 1 \leq i \leq k-2}$ is a $\kPROD$ "separator" of $(R'_1,R'_2)$.

    Conversely, if $S' = (A_1 \times B_1) \cup \dotsb \cup (A_k \times B_k)$ is a $\kPROD$ "separator" of $(R'_1,R'_2)$, then for every $i$ there must be some $j_i$ such that $A_{j_i} \times B_{j_i}$ contains $(a_i,b_i)$. Observe that 
    \begin{itemize}
        \item $A_{j_i} \cup B_{j_i}$ cannot contain any $a_{i'}$ or $b_{i'}$ for $i' \neq i$, and
        \item $A_{j_i} \cup B_{j_i}$ cannot contain any $w \in \A^*$,
    \end{itemize}
    since otherwise we would have $(A_{j_i} \times B_{j_i}) \cap R'_2 \neq \emptyset$.
    Hence, $\set{i \mapsto j_i}_i$ is injective, and thus $S'$ is of the form $S' = (A_1 \times B_1) \cup (A_2 \times B_2)  \cup (\set{a_1} \times \set{b_1}) \cup \dotsb \cup (\set{a_{k-2}} \times \set{b_{k-2}})$. We can further assume that $A_1,B_1,A_2,B_2$ do not contain any $a_i$ or $b_i$ since otherwise we can remove them while preserving the property of being a $\kPROD$ "separator" of $R'_1$ and $R'_2$.
    Hence, $S \defeq (A_1 \times B_1) \cup (A_2 \times B_2)$ must cover $R_1$ and be disjoint from $R_2$, so $S$ is a $\kPROD[2]$ "separator" of $R_1$ and $R_2$.
\end{proof}

\section{Separating Visibly Pushdown Languages}
\paragraph*{Visibly pushdown automata.}
Visibly pushdown automata were introduced by Alur and Madhusudan~\cite{AlurMadhusudan04}, motivated by the verification of programs with recursive procedure calls.
They are pushdown automata in which the kind of operation performed on the stack---pushing a symbol, popping a symbol, or leaving the stack unchanged---is determined by the letter being read.
Hence, the height of the stack along a run only depends on the input word.
As a consequence, once the role of each letter is fixed, the resulting class of languages is closed under union, intersection, complement, concatenation and Kleene star, every such automaton is equivalent to a deterministic one, and problems such as language inclusion, which are undecidable for context-free languages, become decidable~\cite{AlurMadhusudan04}.
VPAs can also be seen as finite automata running on \emph{nested words}~\cite{AlurMadhusudan09}.

\AP
Formally, a ""pushdown alphabet"" is a finite alphabet $\A = \Apush \dcup \Apop \dcup \Atrans$ which is partitioned into ""push letters"" $\intro*\Apush$, ""pop letters"" $\intro*\Apop$ and ""transition letters"" $\intro*\Atrans$ (push and pop letters are called \emph{calls} and \emph{returns} in~\cite{AlurMadhusudan04}).
\AP
A ""visibly pushdown automaton"" ($\intro*\VPA$) $\Aut$ over $\A$ consists of a finite set of states $Q$, an initial state $q_{init} \in Q$, a set of final states $F \subseteq Q$, a finite stack alphabet $Z$, and a finite set of transitions, each of which is of one of the following forms, where $q,q' \in Q$:
\begin{itemize}
  \item a push transition $(q, a, push(z), q')$, where $a \in \Apush$ and $z \in Z$,
  \item a pop transition $(q, a, pop(z), q')$, where $a \in \Apop$ and $z \in Z \cup \set{\varepsilon}$, or
  \item a transition $(q, a, q')$ that does not use the stack, where $a \in \Atrans$.
\end{itemize}
A configuration of $\Aut$ is a pair $(q,\sigma)$ consisting of a state $q \in Q$ and of the content $\sigma \in Z^*$ of the stack, whose top is the last letter of $\sigma$.
When reading a letter $a$ in a configuration $(q,\sigma)$, the automaton can move to the configuration
\begin{itemize}
  \item $(q',\sigma z)$, if it has a push transition $(q, a, push(z), q')$;
  \item $(q',\sigma')$, if $\sigma = \sigma' z$ and it has a pop transition $(q, a, pop(z), q')$ with $z \in Z$;
  \item $(q',\varepsilon)$, if $\sigma = \varepsilon$ and it has a pop transition $(q, a, pop(\varepsilon), q')$---that is, as in~\cite{AlurMadhusudan04}, a "pop letter@pop letters" can be read on the empty stack, which then remains empty; and
  \item $(q',\sigma)$, if it has a transition $(q,a,q')$.
\end{itemize}
A run on a word $a_1 \dotsb a_n$ is a sequence of $n+1$ configurations, starting with $(q_{init},\varepsilon)$, in which the automaton moves from each configuration to the next one by reading the corresponding letter; the word is accepted if it has a run ending in a configuration whose state is final.
The language of a $\VPA$ $\Aut$, denoted by $\lang{\Aut}$, is the set of its accepted words.
A ""phase"" of a "VPA" run is a contiguous segment during which the automaton either never pops or never pushes.
We say that a "VPA" has \emph{two "phases"} if each one of its runs consists of a first "phase" in which it never pops, followed by a second "phase" in which it never pushes; in common terminology, such an automaton makes at most one \emph{turn}.
Abusing notation, we also denote by $\VPA$ the class of languages accepted by these automata.

\paragraph*{$\VPA$ separability.}
The $\VPA/\REG$ \reintro{separability problem} is then the problem of deciding, given two $\VPA$ languages $L$, $L'$ over a "pushdown alphabet" $\A = \Apush \dcup \Apop \dcup \Atrans$, whether there exists a "regular language" $S \in \REG$ over $\A$ such that $L \subseteq S$ and $S \cap L' = \emptyset$ ("ie", whether a "regular language" "separates" $L$ and $L'$).
It has been shown that this problem is undecidable \cite{Kopczynski16}. Here we show that the problem remains undecidable when restricted to $\VPA$ having only two "phases".

\knowledgenewrobustcmd{\encR}[1][R]{\cmdkl{\textit{enc}}(#1)}
Consider the following encoding of a binary relation $R$ into a language $\encR$:
\knowledgenewrobustcmd{\compi}[2]{\cmdkl{#1{\otimes}#2}}
\[
  \AP\intro*\encR \defeq  \set{(\compi 1 u) \# {(\compi 2 v)}^{rev} : (u,v) \in R} \quad \subseteq \quad (\set 1 \times \A)^* \# (\set 2 \times \A)^* 
\]
where $\intro*\compi{i}{(a_1 \dotsb a_n)} = (i,a_1) \dotsb (i,a_n) \in (\set i \times \A)^*$.
\begin{claim}\label{cl:encreg-rec}
  $\encR$ is regular "iff" $R$ is "recognizable@recognizable relation".
\end{claim}
\begin{proof}
  For every "recognizable relation" $R$ there is a "regular language" representing $\encR$: it suffices to see $R$ as a finite union of cross-products of "regular languages".
  Similarly, from the regularity of $\encR$ we can extract the "regular languages" passing through $\#$ to build up the union of cross-products.
\end{proof}
\begin{claim}\label{cl:encRvpa-aut}
  $\encR$ is a "VPA" language if $R$ is "automatic@automatic relation" and "length-preserving".
\end{claim}
\begin{proof}
For any "length-preserving", binary, "automatic relation" $R \subseteq \A^* \times \A^*$  represented by an automaton $\Aut_R=(Q,\delta,q_0,F)$, there is a "VPA" $\Aut_{\encR}$ representing $\encR$, by setting $\Apush = \set{(1,a): a \in \A}$, $\Apop = \set{(2,a): a \in \A}$, and $\Atrans = \set{\#}$ and defining 
\begin{itemize}
  \item $\A \cup \set{\hat a : a \in \A}$ as stack alphabet,
  \item a set of states $\set{q_{init},q_{pop},q_{acc}} \cup Q$, with $q_{init}$ as initial state and $q_{acc}$ as final,
  \item a transition $(q_{init}, \#, q_{acc})$ if the initial state of $\Aut_R$ is also final,
  \item $(q_{init}, (1,a), push(\hat b), q')$ for every $(q_0,(a,b),q')$ in $\Aut_R$,
  \item transitions pushing the second component of transitions:  $(q, (1,a), push(b), q')$ for every $(q,(a,b),q')$ in $\Aut_R$, 
  \item pop transitions: $(q_{pop}, (2,a), pop(a),q_{pop})$ and $(q_{pop}, (2,a), pop(\hat a),q_{acc})$ for every $a \in \A$, and
  \item a transition $(q,\#,q_{pop})$ for every final state $q \in F$ of $\Aut_R$.
\end{itemize}
Observe that $\lang{\Aut_{\encR}} = \encR$.  
\end{proof}

\begin{lemma}\label{lem:reux-autrec-vparec}
  There is a reduction from the $\AUT/\REC$ "separability problem" for "length-preserving" relations to the $\VPA/\REG$ "separability problem". Further, the "VPAs@VPA" involved use only two "phases".
\end{lemma}
\begin{proof}
  Let $R_1,R_2$ be two "length-preserving" "automatic relations" over $\A$. We show that $R_1$ and $R_2$ are separable by a recognizable relation if, and only if, the VPA languages $\encR[R_1]$ and $\encR[R_2]$ over $(\set{1}\times \A, \set{2}\times\A, \set{\#})$ are separable by a regular language.

  For the left-to-right direction, if $R_1,R_2$ are separable by a "recognizable relation" $R$, then $R_1 \subseteq R$ and $R \cap R_2 = \emptyset$.
  Hence, $\encR[R_1] \subseteq \encR[R]$ and $\encR[R] \cap \encR[R_2] = \emptyset$.
  In other words, the "VPA" languages $\encR[R_1]$ and $\encR[R_2]$ are separable by the "regular language" $\encR[R]$.

  For the right-to-left direction, if there exists some "regular language" $L$ such that $\encR[R_1] \subseteq L$ and $L \cap \encR[R_2] = \emptyset$, we can assume that $L$ is contained in $(\set{1}\times\A)^*\#(\set{2}\times\A)^*$, since otherwise we can intersect it with $(\set{1}\times \A)^*\#(\set{2}\times \A)^*$ and the result is still a regular separator. 
  We can then express $L$ as $\bigcup_{i \in I} L_i \# S_i$ for "regular languages" $\set{S_i}_{i \in I}$ and $\set{L_i}_{i \in I}$. 
  Note that the "recognizable relation" $R = \bigcup_{i\in I} \tilde L_i \times \tilde S_i^{rev}$ is such that $\encR = L$, where $\tilde L_i = \set{w : \compi{1}{w} \in L_i}$ and $\tilde S_i = \set{w : \compi{2}{w} \in S_i}$.
  Hence, $R_1$ and $R_2$ are separable by $R$.
\end{proof}

\begin{corollary}[of \Cref{cor:autrec-undec,lem:reux-autrec-vparec}]\label{cor:vpa-reg-sep-undec}
  The $\VPA/\REG$ "separability problem" is undecidable, even when restricted to two-"phase" automata.
\end{corollary}

\section{Open Problems}
\label{sec:discussion:open}

We close the paper with some questions that our results leave open.

\begin{itemize}
    \item \textbf{Complexity of finite colorability.}
    The problem of whether an "automatic graph" admits a "finite coloring" is hard for the class of co-recursively enumerable sets, and it belongs to $\Sigma^0_2$.
    Is it $\Sigma^0_2$-complete?
    On the graphs $\GT$ used in our reduction, having a "finite coloring" is equivalent to having a "$2$-coloring@$k$-coloring"; a proof of $\Sigma^0_2$-hardness would thus require "automatic graphs" whose "chromatic number" is finite but cannot be bounded in advance.

    \item \textbf{Bounded cliques.}
    It is decidable whether an "automatic graph" contains an infinite clique~\cite[Corollary~5.5]{KuskeLohrey10}.
    In~\cite[Conjecture~7.3]{BarceloFM23} we conjectured that it is also decidable whether the cliques of an "automatic graph" have bounded size.
    This question remains open, and the constructions of this paper do not seem to shed any light on it.

    \item \textbf{Graphs of bounded degree.}
    Every vertex of $\GT$ has finitely many neighbors---as is the case in every "length-preserving" "graph"---but their number is unbounded.
    This is unavoidable in \Cref{thm:2rc-infchrom-nonrecsep}, since a "graph" in which every vertex has at most $d$ neighbors has a "$(d+1)$-coloring@$k$-coloring".
    We do not know, however, whether every "automatic graph" of bounded degree has a regular "finite coloring", nor whether the "regular colorability problem" is decidable for such graphs.

    \item \textbf{Smaller classes of colors and of separators.}
    Our undecidability results define colors via a star-free property.
    It would be interesting to understand what happens for restricted classes of languages.
    A natural candidate is the class of piecewise testable languages, for which separability is known to be decidable for context-free languages, and beyond~\cite{CMRZZ17}: is it decidable whether two "automatic relations" can be "separated@separates" by a finite union of products of piecewise testable languages?

    \item \textbf{Visibly one-counter automata.}
    Our results do not apply to visibly one-counter automata.
    To the best of our knowledge, the decidability of regular separability for visibly one-counter automata over a common "pushdown alphabet" has not been settled in the literature; see the discussion in~\cite[Remark~32]{CzerwinskiLasota19}.
\end{itemize}

\section*{Acknowledgment}
\noindent Figueira is partially supported by ANR EXPAND, grant ANR-25-CE23-1215. Barcel\'o is funded by the National Center for Artificial Intelligence CENIA FB210017, Basal ANID.
\bibliographystyle{alphaurl}
\bibliography{long,bib,new-entries}
\end{document}